\documentclass{article}
\usepackage{graphicx} 
\usepackage{amsmath} 
\usepackage{amsfonts}
\usepackage{url}
\usepackage{amssymb}
\usepackage{mathtools}
\usepackage{hyperref}
\usepackage{color}
\usepackage{xcolor}
\usepackage[margin=1in]{geometry}
\usepackage{xcolor} 
\usepackage{soul}
\usepackage{cleveref}
\usepackage{longtable}
\usepackage{booktabs}
\usepackage{authblk}

\newcommand{\code}[1]{\texttt{#1}} 

\title{A ridge basis for inverse MHD equilibrium calculations with sharp plasma boundaries}
\author[1]{Siena Hurwitz}
\author[1]{Matt Landreman}
\affil[1]{Institute for Research in Electronics and Applied Physics, University of Maryland, College Park, MD 20742 USA}
\date{December 31, 2026}

\begin{document}

\maketitle

\begin{abstract}
The separatrix of a toroidal fusion plasma bounds the region that ideal MHD equilibria describe and plays a key role in divertor behavior. Even so, inverse equilibrium solvers such as \code{VMEC} and \code{DESC} struggle to model the sharp ridges a separatrix forms along its X-lines. To represent an arbitrary separatrix and compute equilibria up to it, we construct a \textit{ridge basis}, based upon the conventional Fourier-Zernike basis, that generates sharp corners along prescribed X-lines while keeping the magnetic field bounded and continuous; the current density is also bounded for suitable choices of the rotational transform and pressure profiles. We present two methods of imposing the boundary: the standard `hard boundary' constraint, which fixes the boundary to its initial fit, and a new `soft boundary' method, which lets the boundary move during the solve, subject to a penalty on its distance from the separatrix. We test the basis on a two-dimensional field with a pentagonal separatrix and a known analytic solution, and on equilibria whose last closed flux surface is the $\iota=5/5$ W7-X vacuum separatrix. In the first case, the ridge basis with a soft boundary reproduces the exact poloidal field to about $3\%$, with nearly six times lower field error and around twenty times lower boundary error than a hard boundary Zernike solve with a similar number of degrees of freedom. For W7-X, the same comparison gives a boundary error roughly $50$ to $100$ times lower, though generally at the cost of a higher force balance error.
\end{abstract}

\section{Introduction}

A key characteristic of toroidal confinement fusion reactors such as the stellarator and tokamak is the separatrix, the surface bounding the confinement region of the plasma. The regions within and outside the separatrix have very different properties, and as such the physics describing them and their impact on a fusion reactor differs. The interior is characterized by a set of field lines that lie on nested \textit{magnetic surfaces} (or \textit{flux surfaces}) about a central magnetic axis. As fusion processes occur here, scientists are most concerned with qualities such as plasma stability, turbulent heat loss, and fusion-born alpha particle confinement. The exterior, by contrast, is characterized by magnetic field lines that are either open or nested on surfaces about secondary magnetic axes in island structures. This is not where fusion reactions occur but where fusion products exit the core, so the primary goal is to direct particle exhaust and heat towards specified locations in the machine. The separatrix can therefore be thought of as a surface separating the region of closed, nested toroidal surfaces from the region of island chains and/or open field lines. As discussed more in Section \ref{subsec: fixed points}, a property of separatrices is the presence of sharp ridges in the surface at so-called \textit{X-lines} (or \textit{X-points} on a Poincaré section). For a visual representation, Figure \ref{fig:W7-X separatrix} shows the interior region and outer island structure of the W7-X stellarator, with sharp ridges visible at the five X-lines. Even when X-lines are not present, high-curvature ridges are still a common feature of optimized stellarators~\cite{sengupta2026optical}.

Flux surface representations are commonly divided into direct methods (which express the flux as a function of position, as in Grad-Shafranov solvers) and inverse methods (which solve for position as a function of flux coordinates, as in common equilibrium solvers such as \code{VMEC} and \code{DESC}) \cite{hirshman1983steepest}. Though direct methods represent a separatrix naturally, inverse methods cannot without special treatment since the separatrix is not a regular coordinate surface. Depending on the context, researchers typically will approximate separatrices with high-resolution smooth series, a computationally inefficient approach that is inaccurate near X-lines. This will be the focus of our paper: constructing a novel spectral representation whose outermost flux surface carries the sharp ridges of an arbitrary, non-stochastic separatrix. 

There are a number of examples in which the inability to model separatrices hinders research, and in which specialized separatrix models have furthered our understanding of toroidal plasmas. First, researchers in various contexts rely on ideal magnetohydrodynamic (MHD) equilibria to model the plasma simply and determine characteristics such as stability and omnigeneity. Typically, numerical solutions have used a smooth boundary surface, neglecting a small plasma region between the separatrix and the chosen computational boundary. This means that some—potentially important—information is lost in the process, which can introduce some degree of inaccuracy unless accounted for. In the context of designing the interior plasma of a stellarator—through a method referred to as \textit{Stage I optimization}—researchers rely on codes such as \code{DESC} \cite{dudt2020desc} or \code{VMEC} that spectrally represent the last closed flux surface (LCFS). The solution inaccuracy introduced by the smooth representation can be mitigated, but only to a certain extent and at higher computational cost. For example, the approximately sharp stellarator boundaries in \cite{gaur2025omnigenous} required high resolution and added model complexity, and coil solutions tended to further round off corners and cause X-points to drift from their expected locations. Outside of the optimization context, researchers have long identified plasma phenomena such as the H-mode and edge localized modes (ELMs) as being highly dependent on the structure of the pedestal and separatrix \cite{snyder2002edge}, but numerical studies have historically been sensitive to approximations near the separatrix \cite{webster2009magnetohydrodynamic}. In one interesting example, researchers circumvented this issue by designing an analytic model for a one-null separatrix and used it to explore how the shape of the separatrix affects the stability of ELMs \cite{webster2009magnetohydrodynamic}. 

Another key set of examples concerns divertors, which channel particle exhaust and heat away from the core. The term refers both to the magnetic field configuration that guides escaping plasma and to the plasma-facing components (PFCs) on which that plasma lands. For a stellarator, the three most common forms are the island divertor, the helical divertor, and the non-resonant divertor \cite{davies2025topology}. Island divertors (such as seen in W7-X \cite{renner2004physical}) rely on the island structure ringing a rational separatrix to divert the plasma, and therefore depend on the locations of an island chain's X- and O-points. Helical divertors (such as seen in the LHD~\cite{ohyabu1992helical}) use helically rotating coils to generate X-lines that can divert the plasma along their legs, much like how a tokamak generates nulls with axisymmetric `separatrix coils'. Non-resonant divertors, observed in stellarators such as HSX \cite{bader2017hsx} and adopted as a design criterion for STAR\_Lite~\cite{harrer2026star_lite}, can be seen as a generalization of helical divertors, relying on external coils to impose ridges on the plasma. A recent study found that field lines can be diverted through X-points unpaired with any O-point in a model non-resonant divertor and in several optimized stellarator configurations~\cite{davies2025topology}. Importantly, all three divertor classes depend on the topological X-points of a separatrix and the structures immediately surrounding them. However, under conventional Stage I optimization where the magnetic field is only defined up to a LCFS taken within the separatrix, these divertor structures are not known until a coil set is chosen that prescribes the magnetic field everywhere in space. This means that divertors can only be designed in a roundabout, iterative fashion involving both Stages I and II of stellarator optimization. Some research has attempted to address this gap. Gaur \textit{et al.} attempted to encourage an X-line by targeting a boundary with a sharp ridge during Stage I optimization; field-line tracing showed flaring near the ridge, though a true X-line was not obtained~\cite{gaur2025omnigenous}. In another paper, the authors designed a specific helical lemon-shaped boundary and fit coils to it, demonstrating a clear divertor leg pattern~\cite{elder2026stellarator}.   
Currently, there exists no general method to model a stellarator separatrix, particularly for use in optimization. 

In this paper, we document a novel \textit{ridge basis} that represents toroidal magnetic fields up to an arbitrary separatrix, describe how fixed-boundary equilibrium solves can be performed in this context, and demonstrate that it yields approximate ideal MHD equilibria whose boundaries contain the true sharp corners of a prescribed separatrix. Due to the complexities of a separatrix, we want the ridge basis to accomplish a number of goals. Not only do we design it to model arbitrary nested flux surfaces and allow the LCFS to have sharp corners, but also require that the Jacobian has a finite direction-independent limit so that the magnetic field stays bounded there, a task that is not trivial when dealing with representations involving corners. To accomplish all this, we model the ridge basis after the conventional Fourier-Zernike basis but include a number of additional components to respect the desired behavior. For instance, we include additional \textit{sharp terms} to the flux surface representations to allow for corners to emerge, and apply additional constraints to ensure that the Jacobian has a direction-independent limit about the X-point. We also investigate a new fixed boundary method we term \textit{soft boundary} that fixes the boundary through a penalty on the fit error in order to give the solver additional geometric freedom. 

In Section \ref{sec:background} we provide a background on magnetic coordinate representations, the topological and magnetic properties of X-lines, and an introduction to ideal MHD equilibrium solves. In Section \ref{sec: ridge basis} we describe the requirements of our desired representation and motivate our chosen ridge basis form. In Section \ref{sec: 2D} we use our ridge basis to compute two-dimensional equilibria on a pentagonal-like separatrix and compare the result to a known analytic solution, demonstrating close agreement. In Section \ref{sec: 3D} we compute three-dimensional equilibria with the ridge basis on the W7-X vacuum separatrix and compare to a standard result using the \code{DESC} representation. We discuss our results and their implications in Section \ref{sec: discussion}. Our representation is implemented in the \href{https://github.com/PlasmaControl/DESC/tree/smh/sharp-separatrices}{\code{smh/sharp-separatrices}} branch of \code{DESC}, and we have placed a \href{https://github.com/PlasmaControl/DESC/blob/smh/sharp-separatrices/docs/notebooks/tutorials/sharp_equilibrium.ipynb}{tutorial} in the repository. Our work and data are documented in Zenodo~\cite{hurwitz2026dataset}. 

\section{Background}\label{sec:background}
In Section \ref{subsec:fixed boundary} we review magnetic coordinates and the principles of fixed boundary equilibria calculations. We do so in the context of the \code{DESC}~\cite{dudt2020desc} stellarator suite as this is the library we use to implement and test our ridge basis. In Section \ref{subsec: fixed points} we discuss the properties of separatrices and derive some key magnetic features of X-points. 

\subsection{Magnetic fields and MHD equilibria}
\label{subsec:fixed boundary}
It is conventional to describe equilibrium magnetic fields in a computational domain with the magnetic coordinates $(\psi,\theta,\zeta)$, where $\psi$ is the toroidal flux label, $\theta$ is any poloidal angle, and $\zeta$ is any toroidal angle \cite{imbert2024introduction}. It can be preferable, however, to use a different radial coordinate linear in distance as the toroidal flux label scales with the square of distance. In particular, we use the coordinate
\begin{equation}
    \rho\coloneq \sqrt{\psi/\psi_b},
\end{equation}
where $\psi_b$ is the toroidal flux of the boundary; this is chosen in order to ensure that $\rho(\psi_b)=1$. Going forward, we will use the $(\rho,\theta,\zeta)$ system. From the divergence-free condition of magnetic fields ($\nabla\cdot\textbf{B}=0)$ and the assumption of nested surfaces ($\textbf{B}\cdot\nabla\psi=0)$, it can then be shown that the contravariant form of the magnetic field is
\begin{equation}\label{B}
    \textbf{B}=\frac{\partial_\rho\psi}{2\pi\sqrt{g}}  \left[\left(\iota-\frac{\partial\lambda}{\partial\zeta}\right){\textbf{e}}_\theta+\left(1+\frac{\partial\lambda}{\partial\theta}\right){\textbf{e}}_\zeta\right],
\end{equation}
where $\lambda=\lambda(\rho,\theta,\zeta)$ is the stream function, $\iota=\iota(\rho)$ is the rotational transform, and $\sqrt{g}$ is the Jacobian. In order to represent the shapes of flux surfaces and calculate geometric quantities like $\sqrt{g}$, it is also important to form a real space coordinate system. We describe a cylindrical coordinate system $(R, \phi, Z)$, which we link to the computational frame through the choice $\phi=\zeta$. (Going forward, we will occasionally use the notation $\textbf{R}=R\hat{\textbf{R}}+Z\hat{\textbf{Z}}$). It follows from \eqref{B} that the magnetic field of nested flux surfaces is fully determined through $R$, $Z$, $\lambda$, $\iota$ and $\psi_b$. For the purposes of this work, we also introduce a helical coordinate system $(\rho,\theta_h,\zeta_h)$, where
\begin{subequations}\label{helical coordinates}
    \begin{gather}
        \theta_h\coloneq \theta-\iota_b\zeta\label{eq: theta_h}\\
        \zeta_h\coloneq\zeta\\
        \iota_b\coloneq\iota(1).\end{gather}
\end{subequations}

We choose this form as it implies that $\theta_h$ is constant on X-lines and all other field lines on the separatrix (see Section \ref{subsec: fixed points} for the discussion on fixed points of the magnetic field) under the simple condition that $\lambda$ is constant along the line, which follows from the definition of the field line label as $\alpha\coloneq \theta-\iota\zeta+\lambda$~\cite{imbert2024introduction}. Because $\alpha$ is constant along a field line, each line advances poloidally by $2\pi\iota$ per toroidal turn on average, so on the rational surface $\iota=\iota_b$ every field line closes on itself. Physically, field lines on a separatrix instead approach the X-lines only asymptotically, so treating the separatrix as a closed rational flux surface is an idealization inherent to our flux coordinate description. We can then easily determine the magnetic field $\textbf{B}_h(\rho,\theta_h,\zeta_h)\coloneq \textbf{B}(\rho,\theta,\zeta)$ in this helical system. From \eqref{helical coordinates}, it follows straightforwardly that ${\mathbf{e}}^{\theta_h}={\mathbf{e}}^\theta-\iota_b{\mathbf{e}}^\zeta$ and ${\mathbf{e}}^{\zeta_h}={\mathbf{e}}^\zeta$. Substituting these into  \eqref{B}, we find that
\begin{equation}\label{B_b}
    \textbf{B}_h=\frac{\partial_\rho\psi}{2\pi\sqrt{g}}\left[\left(\iota-\iota_b-\frac{\partial\lambda}{\partial\zeta}-\iota_b\frac{\partial\lambda}{\partial\theta}\right){\textbf{e}}_{\theta_h}+\left(1+\frac{\partial\lambda}{\partial\theta}\right){\textbf{e}}_{\zeta_h}\right].
\end{equation}
As expected, if we assert that $\lambda$ is constant on the X-line, then \eqref{B_b} implies that $B^{\theta_h}=B^\rho=0$ at the X-points.

A plasma is in an ideal MHD equilibrium state when its force balance error 
\begin{equation}\label{force balance}
    \textbf{F}\coloneq \textbf{J}\times\textbf{B}-\nabla p
\end{equation}
is equal to zero, where $\textbf{J}=\textbf{J}(\textbf{r})$ is the current density and $p=p(\rho)$ is the prescribed plasma pressure. By treating this as an optimization problem, one can seek an equilibrium by minimizing the \textit{force balance residual}
\begin{equation}\label{eq:force balance residual}
    {f}\coloneq|\textbf{F}|\Delta V
\end{equation}
over a grid of points, where $\Delta V=\sqrt{g}\Delta\rho\Delta\theta\Delta\zeta$ is the local volume occupied by each grid point. This optimization problem requires two main mathematical components: a spectral representation for the magnetic field, and the proper boundary condition. Given these, the force balance residual \eqref{eq:force balance residual} can be computed and minimized. 

The quantities $R=R(\rho,\theta,\zeta)$, $Z=Z(\rho,\theta,\zeta)$, and $\lambda=\lambda(\rho,\theta,\zeta)$ are all expanded with a Fourier-Zernike basis, which is complete over the unit torus computational domain. For example, the basis functions in the particular formulation that \code{DESC} uses can be written as
\begin{equation}\label{Fourier-Zernike basis}
    \begin{split}\mathcal{Z}_l^m (\rho,\theta) \mathcal{F}^n(\zeta) = \begin{cases}
    \mathcal{R}_l^{|m|}(\rho) \cos(|m|\theta)  \cos(|n|N_\textrm{fp}\zeta),  & m\geq0 \text{ and } n\geq0\\[.1cm]
    \mathcal{R}_l^{|m|}(\rho) \cos(|m|\theta)  \sin(|n|N_\textrm{fp}\zeta),  & m\geq0 \text{ and } n<0\\[.1cm]
    \mathcal{R}_l^{|m|}(\rho) \sin(|m|\theta)  \cos(|n|N_\textrm{fp}\zeta),  & m<0 \text{ and } n\geq0\\[.1cm]
    \mathcal{R}_l^{|m|}(\rho) \sin(|m|\theta)  \sin(|n|N_\textrm{fp}\zeta),  &m<0 \text{ and } n<0
\end{cases},\end{split}\end{equation}
where $\mathcal{R}_l^{|m|}(\rho)$ is a radial polynomial that is complete over $\rho\in[0,1]$, and $(l,m,n)$ are the radial, poloidal, and toroidal mode numbers, respectively, and $N_\textrm{fp}$ is the number of field periods. Any arbitrary function $f(\rho,\theta,\zeta)$ can then be expanded with this basis as $f=\sum_{lmn}f_{lmn}\mathcal{Z}_l^m(\rho,\theta)\mathcal{F}^n(\zeta)$, where $f_{lmn}$ are the mode amplitudes, and $(L,M,N)$ are the radial, poloidal, and toroidal resolutions, respectively. A similar form holds for the double Fourier basis $\mathcal{F}^m(\theta)\mathcal{F}^n(\zeta)$ with mode amplitudes $f_{mn}$, which can be used to represent individual flux surfaces. 

The most conventional and straightforward constraint that is then applied to this optimization problem is the `hard' fixed boundary constraint, in which the $\rho=1$ surface is frozen. Because $\mathcal{R}_l^{|m|}(1)=1$, it follows from the basis representation \eqref{Fourier-Zernike basis} that fixing the boundary amounts to a linear constraint
\begin{subequations}\label{fixed boundary linear constraint}
    \begin{gather}
        \sum_l R_{lmn}=R_{b,mn},\\
        \sum_l Z_{lmn}=Z_{b,mn},
    \end{gather}
\end{subequations}
on the mode amplitudes of $R$ and $Z$, where $R_{b,mn}$ and $Z_{b,mn}$ are the mode amplitudes of the LCFS. Note that there is significant freedom in the choice of $R_{lmn}$ and $Z_{lmn}$ as only their sum over $l$ is constrained. For example, \code{DESC}'s initial guess sets all modes with $l\neq |m|$ to zero in order to regularize the problem. 

\subsection{Fixed points of the magnetic field}\label{subsec: fixed points}
The \textit{separatrix} of a toroidal plasma is defined as the boundary surface at which flux surfaces transition from nested to non-nested. This transition can occur either in the presence of open and potentially stochastic field lines, or an island chain; for a visual example of an island separatrix, see Figure \ref{fig:W7-X separatrix}. From a Hamiltonian perspective, in integrable systems field lines within a separatrix lie on nested flux surfaces about a central magnetic axis \cite{imbert2024introduction}. For a nearly integrable system, the same is true, except that islands emerge on \textit{resonant surfaces} (surfaces where $\iota$ is rational) and are surrounded by a thin chaotic layer; as integrability is progressively lost, the chaotic layer widens and eventually subsumes the island chains. These island structures are narrower for higher-order rational $\iota$s and wider for \textit{low order rationals}, so a stellarator separatrix island chain typically has a low order rational $\iota$, while the interior plasma is designed to minimize the size of islands by avoiding or quickly passing through low order rational $\iota$s. 

This connection between the Hamiltonian perspective and the rotational transform has topological implications. As the rotational transform of a surface is defined as the average number of poloidal transits of a field line per toroidal transit, there exists on a rational surface some field line that closes upon itself. By definition of a \textit{fixed point} as a location that remains invariant under applications of a map, these strike points of field lines that close upon themselves are referred to as \textit{fixed points of the Poincaré map}. (The field lines themselves can be, less commonly, referred to as \textit{fixed lines}). We write a rational rotational transform as $\iota=N_\textrm{fp}n/m$, where the integers $m$ and $n$ are defined so that $m$ is the number of X-points of the island chain on a cross-section. Because a single field line returns to its starting point after $q=m/\gcd(m,N_\textrm{fp}n)$ toroidal transits \cite{gaur2025omnigenous}, the $m$ X-points lie on $m/q=\gcd(m,N_\textrm{fp}n)$ distinct X-lines.

As discussed in \cite{davies2026characterisation}, it can be demonstrated via a Taylor expansion of the Poincaré map that there are several distinct classes of fixed point. An O-point is one of the most common, corresponding to points such as the magnetic axis and secondary axes of island chains about which flux surfaces elliptically nest. An X-point, on the other hand, is a point about which field lines asymptotically approach or are repelled along two different directions, and is therefore characterized by magnetic surfaces that intersect at sharp angles such as the `X's of island chains. In magnetic island chains these X- and O-points are paired and create the distinct island structure ringing the separatrix, while recent research indicates that non-resonant separatrices may be characterized by unpaired X-points~\cite{davies2025topology}. 

In this work we seek to mathematically represent nested flux surfaces up to a separatrix and, therefore, need to properly understand the behavior of the magnetic field around X-points. In order to do so, we can relate the prior topological perspective of fixed points back to a magnetic perspective through use of the results of Section \ref{subsec:fixed boundary}. There are a number of statements we can make. To lowest order, the fact that an X-line is a field line implies that
\begin{equation}\label{zeroth order condition}
    {B}^{\theta_h}=0\textrm{ along an X-line},
\end{equation}
since $\theta_h$ is constant along the X-line by construction (see \eqref{eq: theta_h}). We subsequently refer to this as the \textit{zeroth order condition}. 

To next order, we consider the shape that flux surfaces form when they intersect at an X-point. Here we assume the standard four-fold `X' shape, though the process should generalize to a more complex snowflake divertor-like shape such as discussed in \cite{ryutov2007geometrical}. To describe this, let us expand some flux label with well-defined derivatives at the separatrix about the $k$th X-point. (In two dimensions the poloidal magnetic field is $\hat{\textbf{z}}\times\nabla\psi_p$, so a smooth and globally-defined field implies a smooth and globally-defined $\psi_p$, but not a smooth toroidal flux $\psi$, which is undefined outside the separatrix and satisfies $d\psi/d\psi_p\propto1/\iota\rightarrow\infty$ on it. In three dimensions neither $\psi$ nor $\psi_p$ is necessarily well-defined beyond the separatrix, so instead a label like the helical flux $\psi_h\coloneq\psi_p-\iota_b\psi$ is necessary \cite{reiman1989three, momo2024outside}. Note that $\iota_b=0$ and $\psi_h=\psi_p$ in 2D, so $\psi_h$ is an acceptable label in these cases). Immediately, we have
\begin{equation}\label{first order condition}
    \nabla\psi_h=0\textrm{ along an X-line},
\end{equation}
which we subsequently refer to as the \textit{first order condition}. This follows from the implicit function theorem, which says that a function with a non-zero gradient has a level set that is locally a smooth curve \cite{docarmo1976differential}. Equivalently, a corner at which \eqref{first order condition} is not true is only possible if $\psi_h$—and hence the magnetic field $\textbf{B}$—is not differentiable there. Applying this to a Taylor expansion of $\psi_h$ and reorienting the coordinate system such that the Hessian is a diagonal matrix, we can write that
\begin{equation}\label{psi expansion}
    \psi_h\approx\psi_{h,b}+\frac{1}{2}H_\parallel (\delta R_\parallel)^2-\frac{1}{2}H_\perp(\delta R_\perp)^2,
\end{equation}
where $H_\parallel$ and $H_\perp$ are components of the Hessian along the principal axes in a plane transverse to the X-line, $\delta R_\parallel$ and $\delta R_\perp$ are components of the displacement vector $\delta\textbf{R}$ along the same, and we continue to use the subscript $b$ to denote the boundary or separatrix. Note that this mirrors the well-known result that flux surfaces trace out hyperbolas near an X-point. 

The hyperbolic structure \eqref{psi expansion} has some immediate implications. Expressing the Jacobian $\sqrt{g}^{-1}=\nabla\rho\cdot(\nabla\theta\times\nabla\zeta)$ with the well-defined quantity $\psi_h$, we have that
\begin{equation}
    \sqrt{g}=\frac{(\iota-\iota_b)\,\psi'(\rho)}{\nabla\psi_h\cdot(\nabla\theta\times\nabla\zeta)},
\end{equation}
where we used $\nabla\psi_h=(d\psi_h/d\rho)\nabla\rho$ and applied the chain rule. Here $\psi'(\rho)=2\psi_b\rho$ is finite, $\nabla\zeta$ is bounded because $\zeta=\phi$ is the cylindrical angle, and we take $\theta$ to be a poloidal angle with bounded gradient. Approaching an X-point from inside the separatrix, the denominator vanishes in proportion to the distance $d$ from the X-point by \eqref{psi expansion}, while the numerator vanishes only logarithmically, $\iota-\iota_b\propto1/\ln(1/d)$~\cite{reiman1989three}. The resulting limit implies that
\begin{equation}\label{eq:Jacobian x-point}
    \sqrt{g}\rightarrow\infty\textrm{ towards an X-point}
\end{equation}
in proportion to $1/(d\ln(1/d))$. From \eqref{B_b} it follows too that
\begin{equation}\label{eq: partial lambda x-point divergence}
    1+\frac{\partial\lambda}{\partial\theta}\sim\sqrt{g}\rightarrow\infty\textrm{ towards an X-point}
\end{equation}
as $B^{\zeta_h}$ must be finite. 

\section{Ridge basis}\label{sec: ridge basis}
In this Section, we will describe a ridge basis that generates nested flux surfaces analogous to a Fourier-Zernike expansion, but with a separatrix-like structure on the outermost boundary that matches the rotational transform $\iota_b=N_\textrm{fp}n_b/m_b$. Though separatrices inherently have at least a small degree of chaos associated with them, we treat them as non-stochastic in order to match our assumption of good flux surfaces. In Section \ref{sec: requirements} we describe the requirements such a ridge basis must satisfy, based on the results of the previous Section. In Section \ref{ridge model derivation}, we derive a model that satisfies the criteria and explain the process we used. In Section \ref{subsec: ridge basis equilibria} we summarize the results and describe how the model can be used in the context of equilibrium solves. We recommend skipping to Section \ref{subsec: ridge basis equilibria} if you are primarily concerned with usage of the ridge basis. 

\subsection{Requirements}\label{sec: requirements}
The first—and most obvious—requirement on the ridge basis is that it should allow for arbitrarily nested flux surfaces and a boundary with $m_b$ sharp corners. As part of this, we desire that the basis be complete, that it allows for the boundary to be fixed through a linear constraint such as \eqref{fixed boundary linear constraint}, and that the geometry of each corner be able to be precisely controlled. Second, we require that the basis create a magnetic field that is bounded and continuous at a corner. We do not, however, seek to satisfy every physical property of X-points as laid out in Section \ref{subsec: fixed points} as this proves quite difficult and we consider it outside the scope of this project. In particular, we choose not to enforce the hyperbolic structure \eqref{psi expansion}, since this would require that the basis precisely mirror the logarithmically asymptotic structure of the rotational transform and, by \eqref{eq:Jacobian x-point} and \eqref{eq: partial lambda x-point
divergence}, the corresponding divergences of $\sqrt{g}$ and $\partial\lambda/\partial\theta$. The first order condition \eqref{first order condition} does still hold, though along the entire boundary rather than only at the X-lines: $\nabla\psi_h=(\iota-\iota_b)\psi'(\rho)\nabla\rho$ by the chain rule, which equals zero at the boundary for bounded $\nabla\rho$. Although this is unphysical, we consider it acceptable given that ideal MHD itself makes simplifying assumptions such as continuously nested flux surfaces.

By dropping the hyperbolic structure \eqref{psi expansion}, we no longer have that $\sqrt{g}$ and $\partial\lambda/\partial\theta$ blow up, though these quantities can still \textit{nearly} blow up. For that reason, we require that $\lambda$ be expanded in such a way that 
\begin{equation}\label{weak lambda condition}
    1+\frac{\partial\lambda}{\partial\theta}\sim\sqrt{g} \textrm{ near an X-point}.
\end{equation}
From before, we also still choose to enforce the zeroth order condition \eqref{zeroth order condition}. Because $\sqrt{g}$ is now finite, it follows from \eqref{B_b} that this condition is
\begin{equation}\label{zeroth order condition explicit}
    \frac{\partial\lambda}{\partial\zeta}+\iota_b\frac{\partial\lambda}{\partial\theta}=0 \textrm{ along an X-line}.
\end{equation}

\subsection{Constructing the basis}
\label{ridge model derivation}
Now, we will construct a ridge basis from the previously stated requirements. Though there are presumably other options, we treat the ridge basis as a modification of the Fourier-Zernike basis, as this basis already has a number of desirable properties. Unlike with the standard representation, we will allow for the basis representation of $R$ and $Z$ to be different than that of $\lambda$ as they face different sets of requirements. For instance, $R$ and $Z$ must have some sharp corner-like term as they describe flux surfaces, while $\lambda$ should have Jacobian-like behavior near an X-point \eqref{weak lambda condition}. 

\subsubsection{\texorpdfstring{$R$}{TEXT} and \texorpdfstring{$Z$}{TEXT} components}
\label{sec:R and Z}
We will begin by determining a proper basis form for $R$ and $Z$. For simplicity, let us perform the majority of this discussion in a two-dimensional toroidal cross-section, where we note that all results can be generalized to full 3D. In computational space, we take our magnetic coordinates to be $(\rho,\theta)$ and will primarily use the complex polar form 
\begin{equation}
    \label{z polar}z=\rho e^{i\theta}.
\end{equation}
We will also use a polar coordinate system $(r,\varphi)$ of the form
\begin{equation}\label{z local}
    z=z_k(1-re^{i\varphi})
\end{equation}
that is local to the location $z_k$ of the $k\textrm{th}$ X-point in order to do expansions in small $r$. In this convention, the interior of the boundary near the corner ($\rho<1$) corresponds to $-\pi/2<\varphi<\pi/2$, and the two sides of the corner lie along $\varphi=\pm\pi/2$. In real space, we will work primarily in matrix notation and describe surfaces as
\begin{equation}\label{X matrix} 
    X\coloneq\begin{pmatrix}
        R\\Z
    \end{pmatrix}.
\end{equation}
We will continue to use the subscript $k$ to denote the $k\textrm{th}$ of $m_b$ corners. 

Consider some function $F(\rho,\theta)$ expanded in terms of Zernike basis functions and a sharp-cornered map $S(\rho,\theta)$. There are then three plausible forms for a sharp basis: (1) $S\circ F$, (2) $F\circ S$, and (3) $SF$. In the first, $F$ is locally linear, so $S$ itself must contain the shape of the corners and be specific to each separatrix. For each form we attempted within this first class, all tended to yield poor equilibrium solutions and were difficult to use when modeling arbitrary separatrices. In the second option, $F$ itself is conveniently able to control the shape of the corners because the sharp map is taken as an input. However, we were unable to construct one that has a Jacobian with a direction-independent limit, a quality necessary for ensuring that the magnetic field \eqref{B} is well behaved. An additional limitation is that there exists no obvious and simple linear constraint like \eqref{fixed boundary linear constraint} due to $F$'s composition with $S$; what workarounds we tried yielded subpar results.  The third option, however, combines the best of both worlds. Because $X$ is linear in $F$, the Fourier-Zernike basis can still be used to form a boundary constraint. Additionally, and as will be shown ahead, $F$ can be used to fully control the shapes of the corners.  

\begin{figure}[!htb]
\begin{center}
    \includegraphics[width=200pt]
        {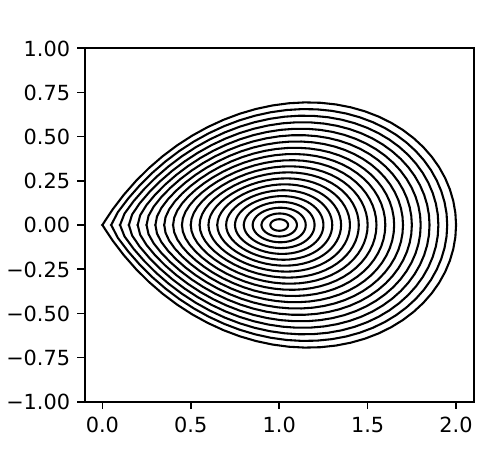}
\end{center}
    \caption{\label{fig: Q_gamma}A plot of \eqref{Q_gamma} for the choice $\gamma=0.65$. Here $m_b=1$, though other choices of $m_b$ are visually indistinguishable since they primarily make the plot multi-valued.}
        \end{figure}

The specific three-dimensional model we propose is 
\begin{subequations}\label{flux surface expansion}
\begin{gather}
    R(\rho,\theta,\zeta)=A_R(\rho,\theta,\zeta)+\textrm{Re}(Q_\gamma(\rho,\theta,\zeta))B_{1,R}(\rho,\theta,\zeta)+\textrm{Im}(Q_\gamma(\rho,\theta,\zeta))B_{2,R}(\rho,\theta,\zeta)\\
    Z(\rho,\theta,\zeta)=A_Z(\rho,\theta,\zeta)+\textrm{Re}(Q_\gamma(\rho,\theta,\zeta))B_{1,Z}(\rho,\theta,\zeta)+\textrm{Im}(Q_\gamma(\rho,\theta,\zeta))B_{2,Z}(\rho,\theta,\zeta),
    \end{gather}
\end{subequations}
which acts as a generalization of the aforementioned $X=SF$ form. Here, analogous to $F$, the $A$s and $B$s are Fourier-Zernike series. Similarly, analogous to $S$, $Q_\gamma$ is a function
\begin{equation}\label{Q_gamma}
Q_\gamma(\rho,\theta,\zeta)\coloneq\frac{|P|}{m_b}e^{i\gamma\textrm{arg} P(\rho,\theta,\zeta)}
\end{equation}
that contains the shape of the corners. Additionally, $\gamma$ is a parameter such that $0<\gamma<1$, and
\begin{equation}\label{P}
    P(\rho,\theta,\zeta)\coloneq 1-(\rho e^{i\theta_h(\theta,\zeta)})^{m_b}.
\end{equation}
A plot of $Q_{\gamma}$ is shown in Figure \ref{fig: Q_gamma}. From here on out, we will refer to $A$ as the \textit{smooth part} and the $B$ terms as the \textit{sharp part}. We will now proceed to justify this form, simplifying once more to a $\zeta=0$ two-dimensional cross-section. We will examine the behavior of this map at the separatrix by expanding in small $r$ about the $k$th corner and, for simplicity, assume the corner is at $\theta_k=0$. 

First, let us expand $Q_\gamma$. Substituting in the local polar coordinate system \eqref{z local} into \eqref{P} and performing an expansion in small $r$, it follows that $P\approx m_bre^{i\varphi}$. Substituting this into \eqref{Q_gamma}, we see in the cross-section that
\begin{equation}\label{kth Q_gamma expansion}
    Q_\gamma\approx re^{i\gamma\varphi}.
\end{equation}
We can perform a similar expansion for the Zernikes. Equating the two expressions  (\ref{z polar}, \ref{z local}) for $z$ and expanding in small $r$, we find that $\delta\rho\coloneq \rho-1\approx -r\cos\varphi$ and $\delta\theta\coloneq\theta\approx -r\sin\varphi$. Substituting this into a Taylor expansion for some function $f=f_k+\nabla f\cdot\delta\textbf{r}$ about the $k$th X-point, where $\delta\textbf{r}\coloneq(\delta\rho,\delta\theta)$ is the displacement in computational space, we see that 
\begin{equation}\label{kth A expansion}
    f\approx f_k-r\left(\frac{\partial f}{\partial\rho}\cos\varphi+\frac{\partial f}{\partial\theta}\sin\varphi\right).
\end{equation}
Combining the results (\ref{kth Q_gamma expansion}, \ref{kth A expansion}) and substituting into the ridge basis \eqref{flux surface expansion} for $R$ and $Z$, we find that
\begin{equation}\label{2D X expansion}
    X\approx A_k+rJ_{k} \hat{e}(\varphi)+rB_k\hat{e}(\gamma\varphi),
\end{equation}
where 
\begin{equation}\label{additional X expansion quantities}
    J_k\coloneq\begin{pmatrix}
        -\frac{\partial A_{R,k}}{\partial\rho} & -\frac{\partial A_{R,k}}{\partial\theta}\\ -\frac{\partial A_{Z,k}}{\partial\rho} & -\frac{\partial A_{Z,k}}{\partial \theta}
    \end{pmatrix},\hspace{5mm}
    B_k\coloneq\begin{pmatrix}
        B_{1,R,k}&B_{2,R,k}\\B_{1,Z,k}&B_{2,Z,k}
    \end{pmatrix},\hspace{5mm}
    \hat{e}(\varphi)\coloneq\begin{pmatrix}
        \cos\varphi\\\sin\varphi
    \end{pmatrix}.
\end{equation}
Note that this form \eqref{2D X expansion} allows for sharp corners: a straight line $(r,\varphi)=(r,\pm\pi/2)$ on the separatrix in computational space gets bent through $\hat{e}(\pm\gamma\pi/2)=(\cos(\gamma\pi/2),\pm\sin(\gamma\pi/2))^T$ in two different directions. 

In order to ensure that the magnetic field is bounded and continuous, we will evaluate the Jacobian of the system. In two dimensions this is simply
\begin{equation}\label{2D determinant}
     \sqrt{g} =\frac{\partial(R,Z)}{\partial(\rho,\theta)} =\frac{\rho}{r}\det\left( \frac{\partial X}{\partial r}, \frac{\partial X}{\partial\varphi} \right),
\end{equation}
where the $\rho/r$ factor arises from the chain rule
\begin{equation*}
    \frac{\partial(R,Z)}{\partial(\rho,\theta)}=\frac{\partial(R,Z)}{\partial(r,\varphi)}\frac{\partial(r,\varphi)}{\partial(x,y)}\frac{\partial(x,y)}{\partial(\rho,\theta)},
\end{equation*}
and $\partial(r,\varphi)/\partial(x,y)=1/r$ and $\partial(x,y)/\partial(\rho,\theta)=\rho$ by \eqref{z polar} and \eqref{z local}. Taking the derivatives of \eqref{2D X expansion}, we see that
\begin{subequations}\label{2D first derivatives}
    \begin{gather}
        \frac{\partial X}{\partial r}=J_k\hat{e}(\varphi)+B_k\hat{e}(\gamma\varphi)\\
        \frac{\partial X}{\partial\varphi}=rJ_k\hat{e}'(\varphi)+r\gamma B_k\hat{e}'(\gamma\varphi).
    \end{gather}
\end{subequations}
To build intuition, consider the special case $B_k=0$ in which we are evaluating the Jacobian of the smooth term alone. From \eqref{2D determinant} and \eqref{2D first derivatives}, we would have that 
\begin{equation*}
    \sqrt{g}=(\rho/r)\det\left(J_k\hat{e}(\varphi),rJ_k\hat{e}'(\varphi)\right)=\rho\det(J_k)\det\left(\hat{e}(\varphi),\hat{e}'(\varphi)\right).
\end{equation*}
By the Pythagorean theorem, this reduces to the special case $\sqrt{g}=\rho\det J_k$ that is independent of the angle $\varphi$. Such a result is not inherent to the sharp $X$ \eqref{2D X expansion}, however: the Jacobian determinant \eqref{2D determinant} of \eqref{2D first derivatives} now contains cross terms between $\hat{e}(\varphi)$, $\hat{e}(\gamma\varphi)$, $\hat{e}'(\varphi)$, and $\hat{e}'(\gamma\varphi)$, and the Pythagorean theorem no longer yields a $\varphi$-independent result. In order to guarantee that the magnetic field is bounded and continuous, we must ensure that the Jacobian is angle-independent about the origin by enforcing the condition $J_k=0$. Explicitly, this would be written from \eqref{additional X expansion quantities} as
\begin{equation}\label{grad A conditions}
    \frac{\partial A_{R}}{\partial\rho}=\frac{\partial A_{Z}}{\partial\rho}=\frac{\partial A_{R}}{\partial\theta}=\frac{\partial A_{Z}}{\partial\theta}=0\textrm{ at the X-points}.
\end{equation}
Under this constraint, it can easily be shown that the Jacobian of the system is the $\varphi$-independent $\sqrt{g}=\rho\gamma\det B_k$. Note that this is \textit{why} we chose the three-term basis form \eqref{flux surface expansion} with a $B_1$ and a $B_2$: the two terms generate the quantity $\hat{e}(\gamma\varphi)$ in \eqref{2D X expansion}, which uniquely allows for the angle-independent Jacobian. For a similar angle-independent concern, we chose $Q_\gamma$ \eqref{Q_gamma} such that it goes to zero at a corner. 

There are a couple of important caveats to this basis form. To see this, note that the ridge basis lacks some freedom that a plain Zernike basis retains: to fit a corner, a Zernike expansion needs four quantities to fit the location and tangent vector, while the ridge expansion needs six quantities to fit the location and \textit{two} tangent vectors. It follows from \eqref{2D X expansion}
that a Zernike expansion has six total knobs in $A_k$ and $J_k$, leaving two free to control geometry such as $\sqrt{g}=\rho\det J_k$. It similarly follows from \eqref{2D X expansion} that the ridge basis has six knobs found in $A_k$ and $B_k$ ($J_k=0$ here), meaning there are zero knobs free. This can be a problem as, from  \eqref{eq:Jacobian x-point}, the optimizer wishes to find a solution with infinite $\sqrt{g}$ at the corners. 

Let us explore this in more detail. Suppose that we Taylor expand $X(1,\theta)\approx X_k+v_\pm\delta\theta_\pm$, where $v_\pm=\partial X_\pm/\partial\theta$ are the edge speeds on each tangent $\varphi_\pm=\pm\pi/2$. Using the earlier result that $\delta\theta\approx -r\sin\varphi$, it follows that $\delta\theta_\pm=\mp r$, and hence that $X\approx X_k\mp rv_\pm$. Comparing to the expansion \eqref{2D X expansion} for $X$ with $J_k=0$, we find that $B_k\hat{e}(\pm\gamma\pi/2)=\mp v_\pm$, which can be solved for $B_1$ and $B_2$ in terms of $v_\pm$. It then follows, using basic algebra and the facts that $\det[\hat{e}(\gamma\pi/2),\hat{e}(-\gamma\pi/2)]=-\sin\gamma\pi$ and $\det[v_+,v_-]=|v_+||v_-|\sin\beta$, that the Jacobian at the $k$th corner is
\begin{equation}\label{corner jacobian}
    \sqrt{g}_k=\gamma\det B_k=\frac{\gamma|v_+||v_-|\sin\beta}{\sin\gamma\pi},
\end{equation}
where $\beta$ is the interior angle of the corner in real space. Importantly, \eqref{corner jacobian} shows that the Jacobian at each corner is completely determined by the edge speeds $v_\pm$, the corner angle $\beta$, and $\gamma$. Moreover, $\sqrt{g}_k$ tends to vanish for obtuse corners $\beta\approx\pi$ as $\sqrt{g}_k\propto\sin\beta$, so that the map becomes nearly singular there. Conversely, as $\gamma\rightarrow1$ the Jacobian diverges as $\sqrt{g}_k\propto 1/\sin\gamma\pi$ for a fixed corner geometry, meaning that the sharp coefficients $B_k$ grow without bound and the fit becomes ill-conditioned. There will therefore be a suitable range of $\gamma$ that is below one but not \textit{too} close to it, which we determine through scans in Sections \ref{sec: 2D} and \ref{sec: 3D}. Regarding $v_\pm$, these are ordinarily fixed in an equilibrium solve by the fixed boundary constraints such as \eqref{fixed boundary linear constraint}, leaving the optimizer no freedom to adjust the corner Jacobian. One way to restore this freedom is to allow the label $\theta$ on the LCFS to slide, which we explore alongside the standard fixed boundary in Section \ref{subsec: ridge basis equilibria}.

\subsubsection{\texorpdfstring{$\lambda$}{TEXT} component}
We now move on to describing a form for the stream function, $\lambda$. In order to satisfy the condition \eqref{weak lambda condition}, let us propose a form $\lambda=\lambda_0+\lambda_1$. Here, we choose that $\lambda_0$ is expanded with a Fourier-Zernike series and $\lambda_1$ satisfies
\begin{equation}
    1+\frac{\partial\lambda_1}{\partial\theta}=c\sqrt{g}\label{lambda 1 condition},
\end{equation}
 where $c$ is some normalization factor that is independent of $\theta$. Integrating both sides of \eqref{lambda 1 condition} over $\theta$, $\lambda_1$ will be single-valued if $c=1/\langle\sqrt{g}\rangle_\theta$, where $\langle\cdots\rangle_\theta$ denotes an average over $\theta$. This then gives us that
 \begin{equation}\label{lambda 1}
     \lambda_1(\rho,\theta,\zeta)\coloneq\frac{1}{\langle\sqrt{g}\rangle_\theta}\,\mathcal{A}_\theta\left[\sqrt{g}-\langle\sqrt{g}\rangle_\theta\right],
 \end{equation}
 where $\mathcal{A}_\theta$ denotes the zero-mean antiderivative in $\theta$; subtracting the average keeps $\lambda_1$ analytic at the magnetic axis and leaves $\partial\lambda_1/\partial\theta$, and thus \eqref{lambda 1 condition}, unchanged.

The large downside to this form is that the zeroth order constraint \eqref{zeroth order condition explicit} can no longer be expressed as linear in the spectral coefficients since $\lambda_1$ is nonlinear. Noting that this condition is equivalent to $\partial \lambda/\partial\zeta|_{\theta_h}=0$, we can employ a trick: make the further choice that 
\begin{equation}\label{eq: lambda full form}
    \lambda(\rho,\theta,\zeta)=\lambda_0(\rho,\theta,\zeta)+\lambda_1(\rho,\theta,\zeta)-E(\rho,\theta,\zeta)
\end{equation}
and choose $E$ such that $\left(\partial(\lambda_1-E)/\partial\zeta\right)|_{\theta_h}=0$ along a ridge, meaning that only the $\lambda_0$ term would contribute to the zeroth order condition. The only difficulty is to determine the form of $E$ itself. To begin, suppose that we write
\begin{equation}\label{E}
    E(\rho,\theta,\zeta)\coloneq\sum_{\textrm{corner }k}w_k(\rho,\theta_h(\theta,\zeta))\lambda_1(1,\theta_{h,k}+\iota_b\zeta,\zeta).
\end{equation}
It can be shown at the $j\textrm{th}$ corner that this would satisfy $\partial(\lambda_1-E)/\partial\zeta=0$ provided $w_k(1,\theta_{h,j})=\delta_{jk}$. Note that this form also still allows \eqref{eq: lambda full form} to satisfy \eqref{weak lambda condition}: $\lambda_1$ was designed with \eqref{lambda 1 condition} such that $1+\partial\lambda_1/\partial\theta$ is proportional to $\sqrt{g}$; although \eqref{E} equals $\lambda_1$ at the corner, $\partial E/\partial\theta$ bears no such similarity to $\partial\lambda_1/\partial\theta$ since $E$ depends on $\theta$ only through the smooth weights $w_k$, with $\lambda_1$ evaluated at the fixed corner angles $\theta_{h,k}$. We must then just determine the proper form of $w_k(\rho,\theta_h)$. To do so, we can note that $(1/m_b)\sum_{q=0}^{m_b-1}\cos(q(\theta_{h,j}-\theta_{h,k}))=\delta_{jk}$ because $\theta_{h,k}-\theta_{h,j}=2\pi(k-j)/m_b$ and $\sum_{q=0}^{m_b-1}e^{2\pi iq(j-k)/m_b}=\delta_{jk}m_b$. In order to ensure analyticity with respect to $\rho$ and $\theta_h$, we can simply write that
\begin{equation}
    w_k(\rho,\theta_h)=(1/m_b)\sum_{q=0}^{m_b-1}\rho^q\cos(q(\theta_h-\theta_{h,k})).
\end{equation}
Under stellarator symmetry $\sqrt{g}$ is even, so $\lambda_1$, and therefore $E$, is odd under $(\theta,\zeta)\mapsto(-\theta,-\zeta)$, which preserves the symmetry of $\lambda$.

\subsection{Ridge basis equilibria}\label{subsec: ridge basis equilibria}

Let us first summarize the ridge basis that was derived in the previous Subsection. The real space components $R$ and $Z$ are described by the expansion (\ref{flux surface expansion}-\ref{P}) and subject to the constraint \eqref{grad A conditions} on the derivatives of the smooth part. The stream function is represented with \eqref{eq: lambda full form}, \eqref{lambda 1}, and \eqref{E}, and $\lambda_0$ is subject to the zeroth order condition \eqref{zeroth order condition explicit}. We will denote the resolution of the smooth part as $L$, $M$, $N$, as before, and indicate the resolution of the sharp part by $\tilde L$, $\tilde M$, $\tilde N$. 

As mentioned previously, the fixed boundary linear constraint \eqref{fixed boundary linear constraint} fixes the edge speeds $v_\pm$ and therefore leaves the optimizer no freedom to adjust the corner Jacobian \eqref{corner jacobian}. It is not obvious whether this is detrimental, so we consider two treatments of the boundary and compare them in Sections \ref{sec: 2D} and \ref{sec: 3D}. The first, which we refer to as \textit{hard boundary}, is the standard constraint \eqref{fixed boundary linear constraint} in which the boundary is fixed to its initial fit. The second, which we refer to as \textit{soft boundary}, replaces this constraint with a soft penalty on the boundary error that allows the $\theta$ labels on the LCFS to slide, for which we write the fixed boundary equilibrium objective function as
\begin{equation}\label{ridge objective}
    f=f_F+W^2f_D,
\end{equation}
where $f_F$ is the standard force balance penalty, $W$ is a weight, and
\begin{equation}\label{boundary fit penalty}
    f_D\coloneq \sum_i(\delta\ell_i)d_i^2
\end{equation}
is a boundary fit penalty, where $d_i$ is the minimum distance of the $i\textrm{th}$ point to the target separatrix and $\delta\ell_i$ is the arclength occupied by the $i$\textit{th} point in a cross-section. This boundary fit penalty is not unlike standard coil representations where the curve parameter is free to drift. We add the arclength weighting specifically to make the penalty independent of the parameterization. As the soft penalty no longer strictly fixes the boundary, in this case we also apply an additional linear constraint
\begin{subequations}\label{eq: corner locations}
    \begin{gather}
        R(1,\theta_k(\zeta),\zeta)=R_k(\zeta)\\
        Z(1,\theta_k(\zeta),\zeta)=Z_k(\zeta)
    \end{gather}
\end{subequations}
that fixes the location of the $k$th corner. Because $Q_\gamma=0$ at a corner, this only constrains $A$. For a fair comparison, we apply both boundary treatments to the Fourier-Zernike basis as well.

There are a couple of interesting points to be made about the fact that the ridge basis has three separate terms $A$, $B_1$, and $B_2$, compared to the Fourier-Zernike's one. First, this means that the ridge basis tends to have a much higher number of degrees of freedom, though the effect is somewhat lessened by the substantial number of linear constraints applied to it. For this reason, we later tend to compare the Fourier-Zernike and ridge representations at a similar number of degrees of freedom as opposed to similar resolutions. Another important point to make is that ridge representations are less regularized than Fourier-Zernike ones because their smooth and sharp terms can nearly cancel with one another in the interior. In turn, this means that an equilibrium solve is a less well-posed problem for a ridge basis. In subsequent sections we further discuss the implications. 

We also note that the ridge basis gives bounded current densities only for particular choices of the rotational transform and pressure gradient. Regarding the rotational transform profile, in two dimensions Ampere's law can be written as $\mu_0J_z=\nabla^2\psi_p$, which can be expanded as
\begin{equation}\label{J expansion}
    \mu_0J_z=\frac{d^2\psi_p}{d\rho^2}|\nabla\rho|^2+\frac{d\psi_p}{d\rho}\nabla^2\rho.
\end{equation}
Because $d\psi_p/d\rho\propto\rho\iota$, the first term contains $d\iota/d\rho$. This means that for infinite shear at the boundary, the current density will blow up unless the second term of \eqref{J expansion} perfectly cancels the first term. In a physical solution this cancellation does occur, though the ridge basis is unable to perform it since its $\nabla^2\rho$ is finite along the boundary between corners. This is a particular concern for physical rotational transform profiles, which go as $\iota-\iota_b\propto1/\ln(1/(1-\rho))$ near the boundary~\cite{reiman1989three}, but does not apply to profiles with a finite derivative at the boundary, such as the power series used by \code{DESC}. 

There also exists a requirement on the pressure gradient, which is not specific to the ridge basis. A standard result is that the pressure-driven parallel current density has a Fourier solution in Boozer coordinates, where the $(m,n)$ component is proportional to  $p'(\psi)b_{mn}/(N_\textrm{fp}n-\iota(\psi)m)$ and $b_{mn}(\psi)$ is the corresponding Fourier coefficient of $1/B^2$ \cite{imbert2024introduction}. In order for the current density to be finite at a rational boundary, we must then have that
\begin{equation}
    \lim_{\psi\rightarrow \psi_b}\frac{p'(\psi)b_{mn}(\psi)}{\iota_b-\iota(\psi)}
\end{equation}
is finite for each resonant mode, where $\iota_b=\iota(\psi_b)=N_\textrm{fp}n/m$. In \cite{imbert2024introduction} this becomes a constraint $p'(\psi_b)b_{mn}(\psi_b)=0$, though for solvers that do not control $b_{mn}$, a sufficient condition is to choose the pressure such that the limit of $p'(\psi)/(\iota_b-\iota(\psi))$ is finite at the boundary. 

\section{2D system}\label{sec: 2D}
Before we work in a full three-dimensional system, it is helpful to work with a two-dimensional model as it is simpler to analyze, has a known analytic solution, and helps motivate some of the later work. The system that we will use is
\begin{equation}\label{eq: 2D model}
\textbf{B}=B_z(s,\theta)\hat{\textbf{z}}+\hat{\textbf{z}}\times\nabla\psi_p(s,\theta),
\end{equation}
where 
\begin{subequations}\label{eq: 2D system auxiliary}
    \begin{gather}
        \psi_p(s,\theta)=\frac{s^2}{2}-\frac{1}{5}s^5\cos 5\theta,\label{eq: 2D psi}\\
        (B_z(s,\theta))^2=25-4\psi_p(s,\theta).
    \end{gather}
\end{subequations}
Here $(s,\theta)$ are physical polar coordinates in the cross-section, distinct from the flux coordinate $\rho$, and $\psi_p$ is the poloidal flux per unit axial length (the poloidal flux through one axial period $L_z=2\pi$ is $2\pi\psi_p$). It can easily be shown that this 2D field satisfies pressure-free force balance $(\nabla\times\textbf{B})\times\textbf{B}=0$. Moreover, from \eqref{eq: 2D system auxiliary} we find that $\nabla\psi_p=(s-s^4\cos(5\theta))\hat{\textbf{s}}+s^4\sin(5\theta)\hat{\boldsymbol{\theta}}$, which implies that there are five X-points evenly spaced at $(s,\theta)=(1,2\pi k/5)$. We can see this validated in a plot of the boundary in Figure \ref{fig:2D-fit}. Conveniently, we can use the flux coordinate description \eqref{B} of the magnetic field with the Cartesian coordinates $(x,y,z)$ in place of $(R,\phi,Z)$, noting that $\partial\lambda/\partial z=0$ by the two-dimensional nature of the problem, and that $\iota_b=0$ by virtue of the fact that X-points do not change with $z$. We can also compute and tabulate the exact $\iota(\rho)$ profile using a method detailed in Appendix \ref{appendix: 2D model rotational transform}. As mentioned there, the rotational transform approaches zero at $\rho=1$, and does so in a logarithmically asymptotic manner. 

For the remainder of this Section we attempt to generate and analyze equilibrium solutions using the standard Zernike basis and novel ridge basis. In Section \ref{subsec:2D basis} we describe the two-dimensional basis functions and the fitting of the LCFS to the 2D model's separatrix. In Section \ref{subsec:2D equilibrum solve} we showcase the equilibrium solve and discuss core takeaways.

\subsection{Bases and boundary fitting}
\label{subsec:2D basis}
As the system is two-dimensional, a full three-dimensional set of basis functions is not needed. We therefore neglect the Fourier term in $z$ from the relevant bases. As \code{DESC} is designed for toroidal three-dimensional systems, we implement this code independently in Python. 

\begin{figure}
    \centering
    \includegraphics[width=1\linewidth]{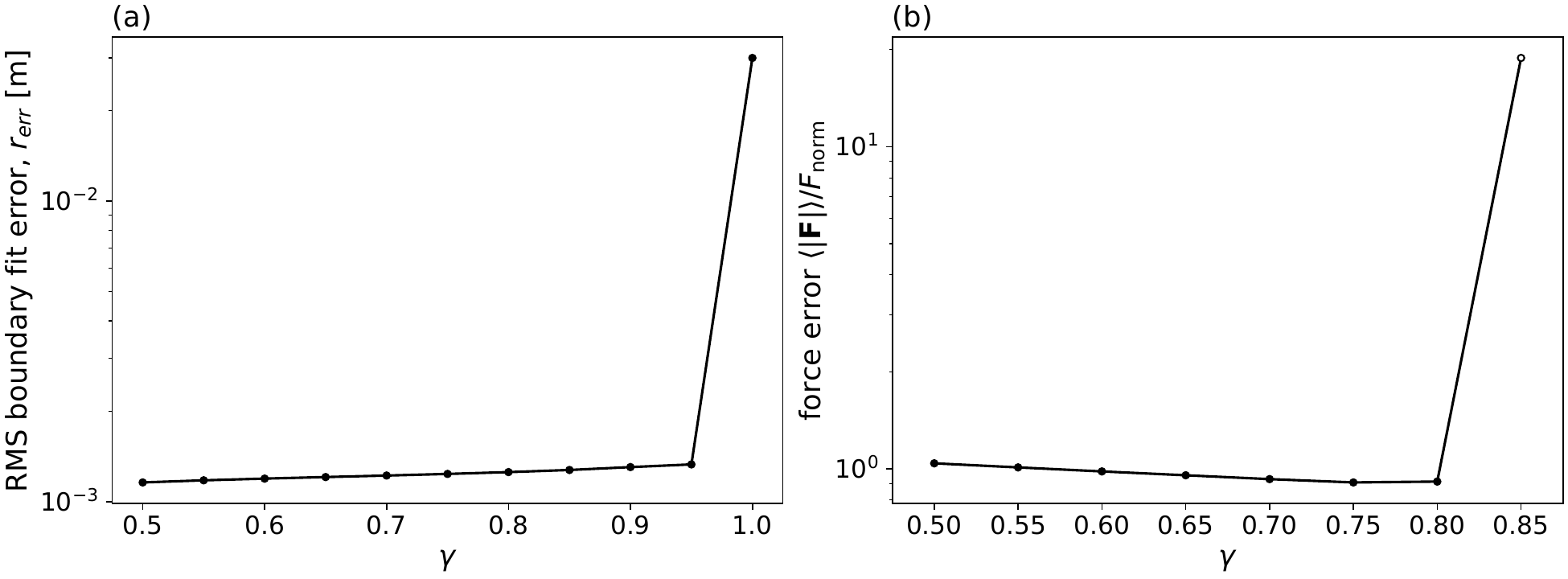}
    \caption{An initial ridge basis scan of (a) the fit error \eqref{eq:2D boundary fit} and (b) the average force error \eqref{force balance} normalized by \eqref{eq:2D F norm}, over various values of $\gamma$ at $L=M=\tilde L=\tilde M=6$ and $W=316$ for the two-dimensional system; the resolutions and weight were chosen as reasonable from the investigations of Section \ref{subsec:2D equilibrum solve}. Here, an open circle represents a solve that did not yield nested flux surfaces.}
    \label{fig:2D gamma scan}
\end{figure}

First, we performed root finding to solve $\psi_p(s_{b,i},\theta_{b,i})=\psi_{p,b}$ for the points $(s_{b,i},\theta_{b,i})$ on the separatrix's contour, where $i$ indexes the points, $\psi_p$ is given by \eqref{eq: 2D psi}, and it follows from this equation that the boundary value is $\psi_{p,b}=3/10$. Given points on the separatrix, we then solved for the basis coefficients that generate this contour. In a manner analogous to \code{DESC}'s initialization, we freed only the $l=|m|$ and $\tilde l=|\tilde m|$ modes for fitting and set the remaining modes to have zero amplitude, which is simplest and yields a particularly smooth initial condition. To fit the Zernike basis, we simply solved for the coefficients that satisfied the least squares problem minimizing the RMS difference between the fitted boundary and the separatrix,
\begin{equation}\label{eq:2D boundary fit}
    r_\textrm{err}^2\coloneq\langle|\textbf{r}(1,\theta_{b,i})-\textbf{r}_b(\theta_{b,i})|^2\rangle_i.
\end{equation}
subject to the boundary passing through the five X-points
as in \eqref{eq: corner locations}. Here, $\textbf{r}(\rho,\theta)=x(\rho,\theta)\hat{\textbf{x}}+y(\rho,\theta)\hat{\textbf{y}}$ is the position described by the basis and $\textbf{r}_b=s_b\hat{\textbf{s}}(\theta_b)$ are the
separatrix points. This is a constrained linear least squares problem, which we solve as described in Appendix \ref{Appendix: LSQ}. To fit the ridge basis, we had to perform additional steps. First, we additionally had to enforce $\partial A/\partial\theta=0$ at the corners; the remaining condition $\partial A/\partial\rho=0$ of \eqref{grad A conditions} is imposed on the interior modes before the solve. Additionally, the problem proved particularly ill-posed and typically resulted in non-nested initial conditions since the smooth and sharp parts could nearly cancel with one another in the interior. To address this, we regularized the problem by truncating the singular value decomposition (SVD) solution, a process also detailed in Appendix \ref{Appendix: LSQ}. In order to determine an optimal value for $\gamma$, we performed scans of both the boundary fit error and normalized force balance error at a moderate Fourier-Zernike resolution, plots of which are shown in Figure \ref{fig:2D gamma scan}; the discussion of force balance and resolution choice is primarily relegated to Section \ref{subsec:2D equilibrum solve}, though we mention it here since it influences our choice of $\gamma$. From the plots, it can be seen that a better boundary fit mildly favors lower $\gamma$, while a better force balance error mildly favors higher $\gamma$ up to a threshold. To strike a compromise, we chose $\gamma=0.65$, though a broad range of choices seem to work quite well. 

\begin{figure}
    \centering
    \includegraphics[width=0.75\linewidth]{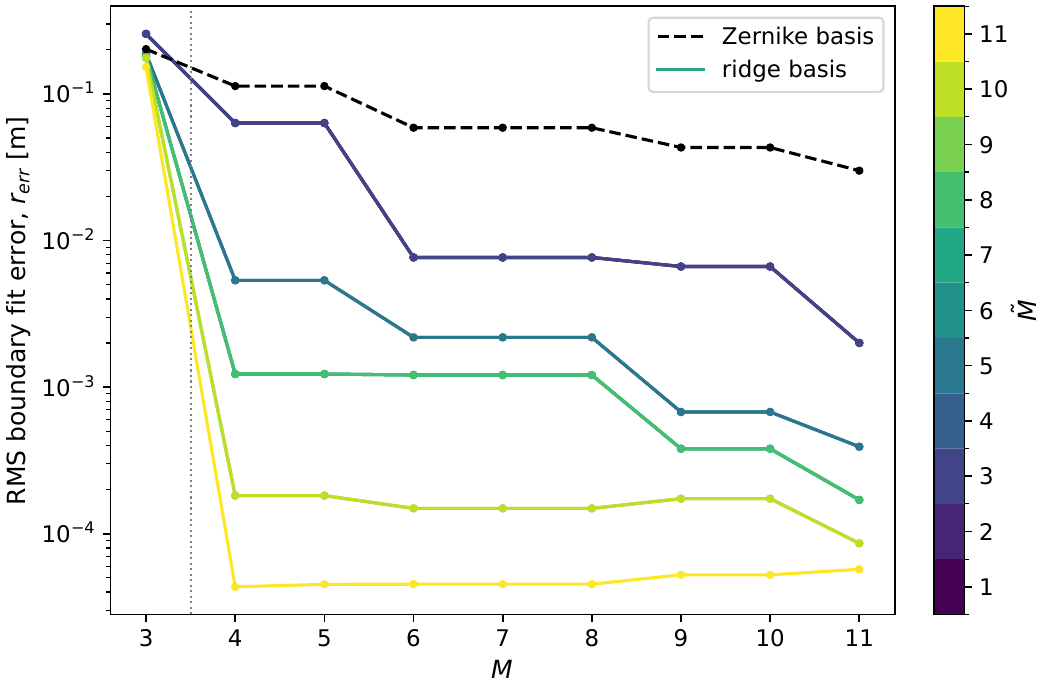}
    \caption{A resolution scan in $M$ and $\tilde M$ of the error of the LCFS fit to the separatrix of the 2D system (\ref{eq: 2D model}, \ref{eq: 2D system auxiliary}) using the Zernike \eqref{Fourier-Zernike basis} and ridge bases  (\ref{flux surface expansion}-\ref{P}). Points to the left of the vertical dotted line indicate resolutions at which there were too few DOFs to satisfy the ridge basis' constraints. The ridge basis uses $\gamma=0.65$. The boundary fit error is given by \eqref{eq:2D boundary fit}.}
    \label{fig:2D fit error resolution scan}
\end{figure}

\begin{figure}
    \centering
    \includegraphics[width=0.85\linewidth]{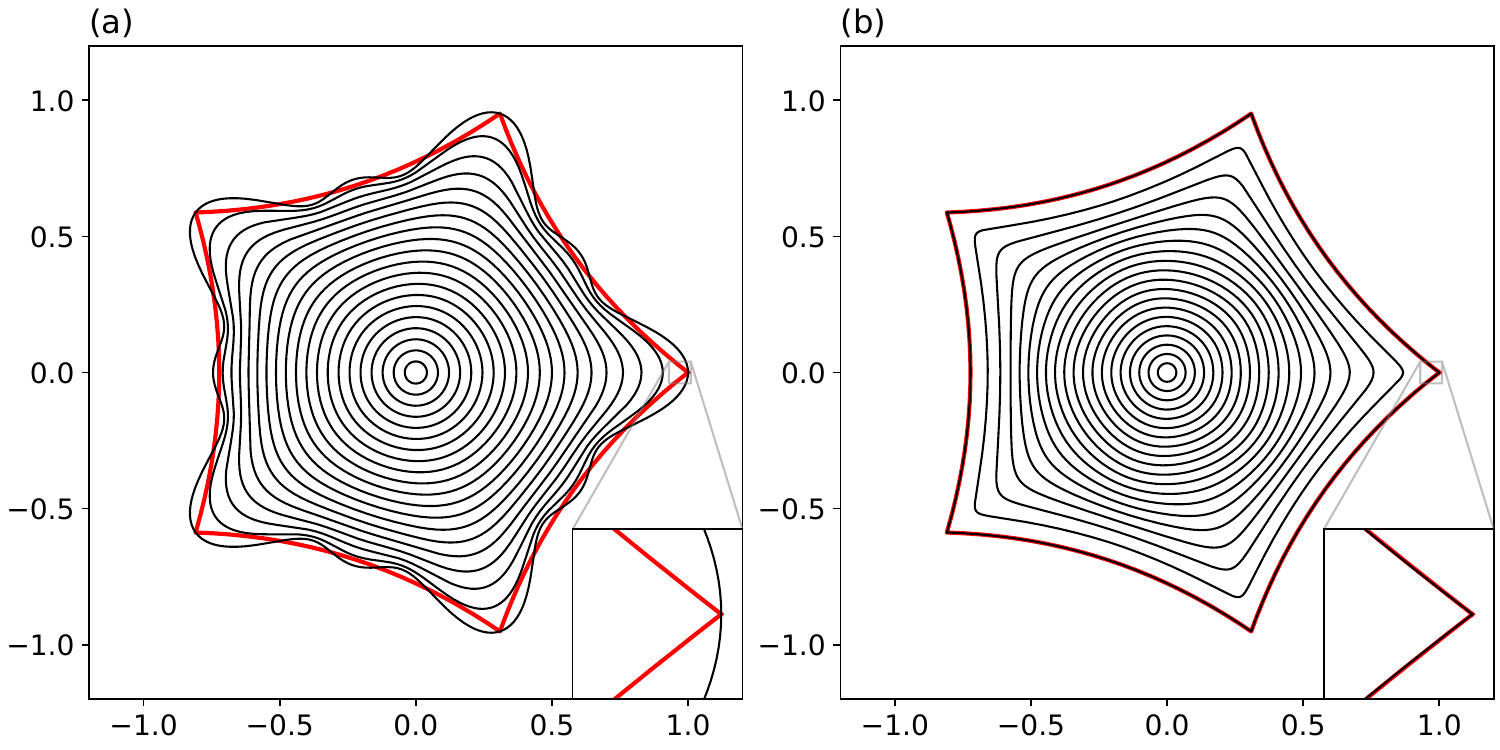}
    \caption{Plots of the $\rho$ contours (black) for the LCFS fit to the separatrix (red) of the 2D system (\ref{eq: 2D model}, \ref{eq: 2D system auxiliary}) using (a) the Zernike basis \eqref{Fourier-Zernike basis} and (b) the ridge basis (\ref{flux surface expansion}-\ref{P}). The fits were done for the Zernike resolution $M=13$, and the ridge resolutions $M=6$ and $\tilde M=9$ with $\gamma=0.65$, where we only used the modes $l=|m|$ and $\tilde l=|\tilde m|$.}
    \label{fig:2D-fit}
\end{figure}

Across the board, the ridge basis gave exceptionally better fits, reducing the error in \eqref{eq:2D boundary fit} by several orders of magnitude between $\tilde M=1$ and $\tilde M=11$. See, for instance, a plot of boundary fit error as a scan over resolution in Figure \ref{fig:2D fit error resolution scan}. This allows for a substantial reduction in the needed number of degrees of freedom (DOFs). Additionally, see Figure \ref{fig:2D-fit} for a visual comparison between the Zernike and ridge basis fits. 


\subsection{Equilibrium solve}
\label{subsec:2D equilibrum solve}
We next solved for the equilibrium state of the system using the Zernike and ridge bases. For the ridge basis, we applied all linear constraints mentioned in Section \ref{subsec: ridge basis equilibria}. Unlike the Zernike basis, the ridge basis possesses inherent $m_b$-fold poloidal symmetry so, in order to reflect this, we modified the grid on which the force balance residual is calculated to possess the same symmetry. We also enforced discrete five-fold symmetry and stellarator symmetry in the bases to reflect the nature of the problem. To mirror the 2D model (\ref{eq: 2D model}, \ref{eq: 2D system auxiliary}) we chose as inputs $\nabla p=0$ and the previously determined $\iota$ profile. For both bases, we used both the hard and soft boundary methods described in Section \ref{subsec: ridge basis equilibria} to compare on equal footing. For the hard boundary method, we minimized the force penalty
\begin{equation}\label{2D force penalty}
    f_F=\frac{1}{F_\textrm{norm}^2}\sum_i|\textbf{F}_i|^2\,\Delta A_i
\end{equation}
alone, where $\textbf{F}_i$ is the force balance error at the $i$th grid point, $\Delta A_i$ 
is the area it occupies, and 
\begin{equation}\label{eq:2D F norm}
    F_\textrm{norm}=\langle|\nabla B^2/2\mu_0|\rangle
\end{equation}
is the area average computed from the exact field. We take the sum over a fixed grid, with $\rho<1$, as the logarithmic $\iota$ profile makes the force error diverge at the boundary. For the soft boundary we minimized the objective  \eqref{ridge objective} equal to the force penalty plus an additional penalty on the boundary fit \eqref{boundary fit penalty}. To compute this penalty, we fit a spline to the separatrix (allowing discontinuous derivatives at the X-lines) and computed the signed distance to it over a dense array of grid points close to the boundary. The fit penalty then interpolates over the stored data to rapidly approximate the distance at any sample point. Using these penalties, we were able to obtain reasonable equilibrium solutions for both bases. We found it important to use a continuation method in order to keep the ridge basis solutions nested since, as mentioned previously, an equilibrium solve is a less well-posed problem for the ridge basis. The continuation method for this basis was as follows: each solve at $(M,\tilde M)$ was initialized from a nested solution at $(M-1,\tilde M)$ or, if there was none, at $(M,\tilde M-1)$, $(M-1,\tilde M-1)$, or from the boundary fit itself as a final attempt. Additionally, to scan over $W$ at a fixed resolution, we similarly began from a solution at intermediate weight and stepped $W$ up and down by factors of approximately $\sqrt{10}$, initializing each solve from the solution at the neighboring weight. For consistency, we applied the same resolution continuation to the Zernike basis, increasing $L=M$ in steps of one.  

\begin{figure}[!tp]
    \centering
    \includegraphics[width=0.75\linewidth]{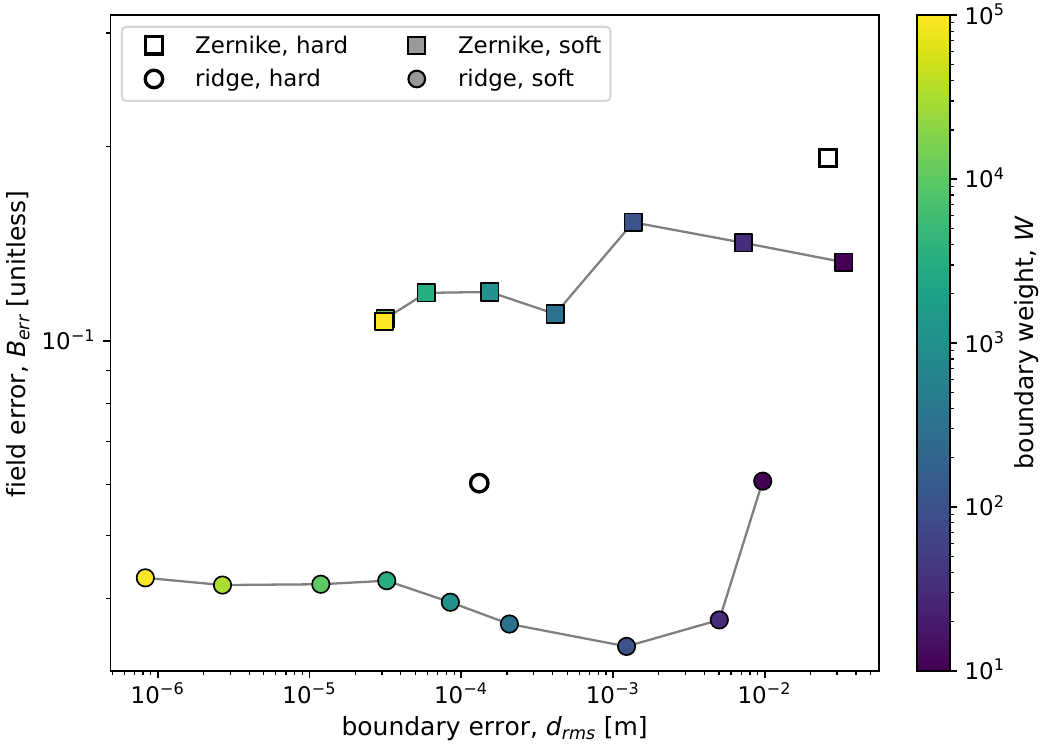}
    \caption{A comparison of the field error and boundary error for equilibrium solves on the 2D system (\ref{eq: 2D model}, \ref{eq: 2D system auxiliary}) using the Zernike and ridge bases with both hard and soft fixed boundary solves. Hollow shapes show the hard boundary solves, while filled shapes show the soft boundary solves and are colored by the boundary weight $W$. The ridge basis (circles) is held at the fixed resolution $L=M=6$ and $\tilde L=\tilde M=9$ with $\gamma=0.65$, and the Zernike basis (squares) at $L=M
=13$. This gives the ridge basis expansion approximately the same number of unfixed DOFs (17 during hard boundary, 26 during soft boundary) as the Zernike expansion (23 during hard boundary, 27 during soft boundary).}
    \label{fig:2D pareto}
\end{figure}

We begin our analysis by discussing the tradeoffs inherent between the accuracy of the equilibrium magnetic field and the boundary fit error, and plot a specific example in Figure \ref{fig:2D pareto}. There, we describe the $\theta$-independent boundary fit error with 
\begin{equation}
    d_\textrm{rms}^2=\langle d_i^2\rangle,
\end{equation}
where $d_i$ was introduced in \eqref{boundary fit penalty} as a closest point distance and the average is arclength-weighted. We also describe the magnetic field error in the cross-section as 
\begin{equation}\label{eq: poloidal field error}
    B_\textrm{err}=\frac{\langle|\textbf{B}_\perp-\textbf{B}_{\perp,\textrm{ exact}}|\rangle}{\langle |\textbf{B}_{\perp,\textrm{ exact}}|\rangle},
\end{equation}
where $\textbf{B}_\perp$ is the poloidal field and the exact solution is taken from \eqref{eq: 2D model}. Here, the fields are evaluated at the same points in physical space, and the averages are Jacobian-weighted. We chose to use the ridge case $L=M=6$ and $\tilde L=\tilde M=9$ as it yielded good results and had approximately the same number of unfixed DOFs (17 during hard boundary, 26 during soft boundary) as the high-resolution Zernike case $L=M=13$ (23 during hard boundary, 27 during soft boundary); we go more into the tradeoffs between the resolution of the sharp and smooth pieces in the next Section. We compute results with both the Zernike and ridge bases using the hard and soft fixed boundary methods, and with a variety of weights for the soft boundary. Examining the plot, we can observe three trends. First, the ridge basis with hard boundary outperforms the Zernike basis with hard boundary, obtaining over two orders of magnitude lower boundary error and a third the field error. Second, the soft boundary gives lower field error and (for stricter weights) lower boundary error for both the Zernike and ridge bases, with the most dramatic improvements seen in the boundary error. Third, the ridge basis using soft boundary predominately forms the Pareto front of the plot, achieving roughly a third as large a field error and up to one and a half orders of magnitude lower boundary error than the Zernike basis with soft boundary. Interestingly, there is also a true minimum in the soft boundary ridge basis plot for $W=100$. A minimum is not unexpected as too strict a boundary penalty will lessen the optimizer's ability to reduce force balance error, while too loose a penalty means that the boundary can distort enough that it no longer sufficiently resembles the problem it is attempting to model, both cases worsening the field error. Compared to the standard hard fixed boundary Zernike solve, this optimum achieves nearly six times smaller field error and around twenty times lower boundary fit error. 

\begin{figure}[!tp]
    \centering
    \includegraphics[width=0.8\linewidth]{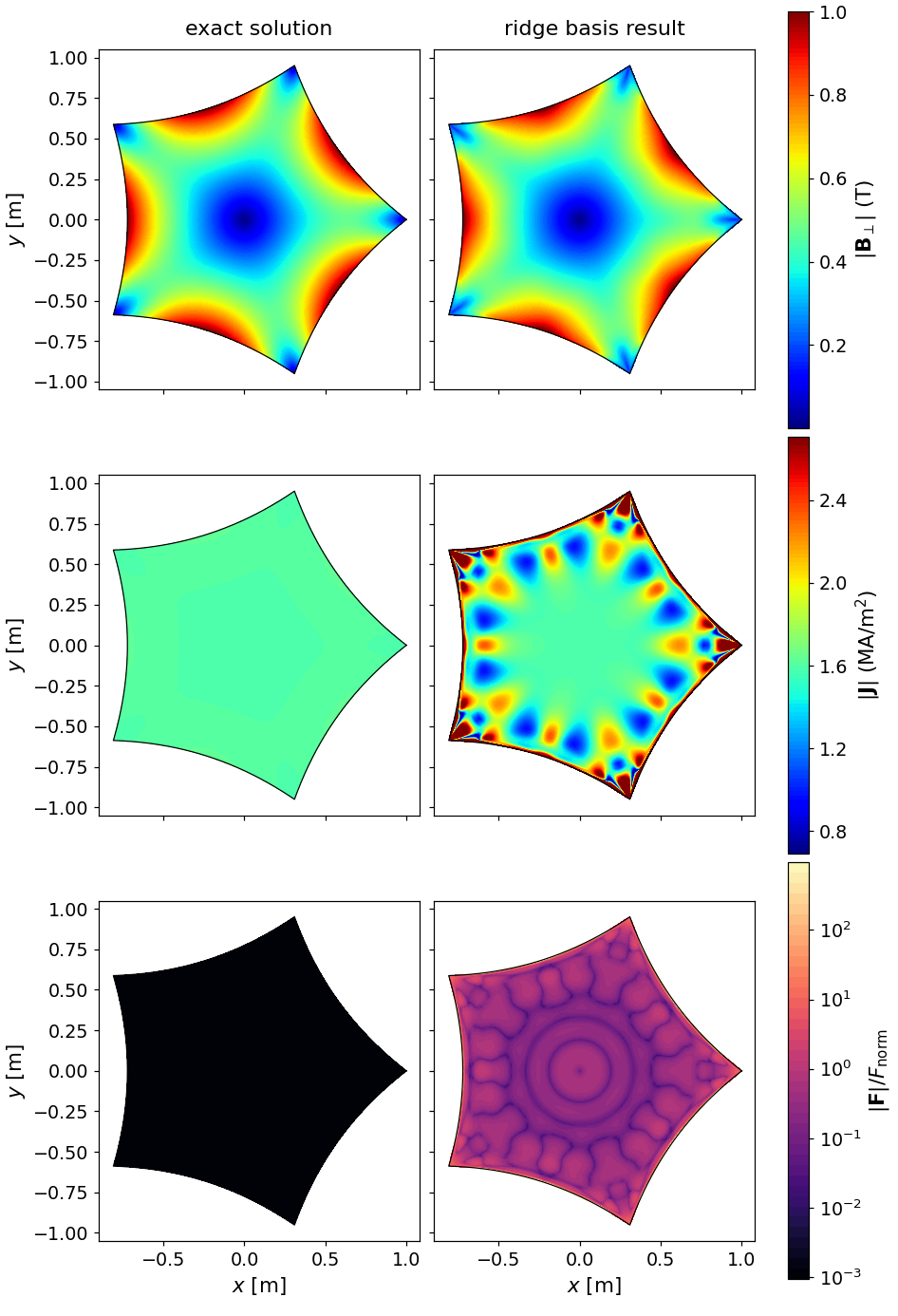}
    \caption{A comparison of quantities (poloidal field magnitude, current density magnitude, force balance error normalized by \eqref{eq:2D F norm}) as plotted on cross-sections within the boundary of the 2D system (\ref{eq: 2D model}, \ref{eq: 2D system auxiliary}). The left column concerns the exact analytic solutions to the system, while the right column concerns the soft boundary force balance solution using the ridge basis at $L=M=6$, $\tilde L=\tilde M=9$, $\gamma=0.65$, and $W=100$. The current density color scale is set by the values at $\rho\leq0.982$, so the thin layer of current at the boundary of the ridge basis solution saturates it.}
    \label{fig:2D panels}
\end{figure}
We continue our analysis by looking more deeply at the aforementioned ridge basis $W=100$ case, and show some quantities plotted with heatmaps in Figure \ref{fig:2D panels}. Here, the leftmost column corresponds to plots of the exact analytic result  (\ref{eq: 2D model}, \ref{eq: 2D system auxiliary}), and the rightmost column to the ridge basis solution. We can make a number of interesting observations. First, we can see in the first row that the structure of the poloidal magnetic field is remarkably similar between the exact solution and ridge basis result, and the majority of the difference occurs in the contours near the corners, which is not particularly surprising given that we do not enforce the hyperbolic structure \eqref{psi expansion}. 

Moving on, we can note from the second row that there is significantly greater difference between the exact and ridge cases for the current density. This is because the current density is a derivative of the magnetic field, and derivatives tend to amplify the high-mode content of series solutions. In this particular example, the current density diverges along the boundary, which is why we set its color scale by the values at $\rho\leq0.982$. This divergence matches our expectations from Section \ref{subsec: ridge basis equilibria}. Finally, the force balance error is also largest near the boundary, as expected from the diverging current density.

\section{3D system: W7-X}
\label{sec: 3D}

Now that we have developed intuition about the ridge basis, we can move on to a more complex three-dimensional toroidal system. We choose to work with the W7-X boundary as it is well-known, has readily available data, and has a largely non-stochastic separatrix with $\iota=5/5$. Unlike in the previous section, we make modifications to and work completely within \code{DESC}. Like in the previous section, in Section \ref{subsec: W7-X separatrix} we explain how we computed the separatrix and detail the boundary fit, and in Section \ref{subsec:3D equilibrum solve} we show the equilibrium solve results. 

\subsection{The separatrix and boundary fitting}
\label{subsec: W7-X separatrix}
Unlike in the previous case in which the magnetic field was prescribed analytically by \eqref{eq: 2D model} and the separatrix could be simply solved for, here we begin with coils that generate a magnetic field and must determine the separatrix from the data. 

First, we determined the locations of the X-points. By definition of a fixed point of the Poincaré map, this amounts to solving
\begin{equation}
    \textbf{f}^{(1)}(\textbf{R}_k)-\textbf{R}_k=0
\end{equation}
for $\textbf{R}_k$, where $\textbf{R}_k=(R_k,Z_k)
$ is the location of the $k$th X-point and $\textbf{f}^{(1)}=(f_R^{(1)},f_Z^{(1)})$ is the Poincaré map after one toroidal transit. For this, we used a \code{scipy} root solve, calculating the Jacobian of the Poincaré map with automatic differentiation. We were able to select for X-points rather than O-points by choosing reasonable initial guesses from a Poincaré plot. 

In order to locate the separatrix, we traced out the innermost stable and unstable manifolds of each X-point, basing our methodology and following definitions largely on the paper \cite{davies2025topology} by Davies \textit{et al}. The concept of the manifolds is rooted in the asymptotic behavior of field lines near X-points. About the X-point, the $n\textrm{th}$ Poincaré mapping $\textbf{f}^{(n)}(\textbf{R})$ in a single cross-sectional plane can be linearized as
\begin{equation}\label{eq: Poincare linearization}
    \textbf{f}^{(n)}(\textbf{R}+\delta\textbf{R})\approx\textbf{f}^{(n)}(\textbf{R})+J_f^{(n)}\delta \textbf{R}=\textbf{R}+J_f^{(n)}\delta\textbf{R},
\end{equation}
where $J_f^{(n)}$ is the Jacobian matrix of the map. We then define the stable and unstable manifolds as the set of all trajectories in this plane that approach or depart an X-point respectively. By the definition of a trajectory it is implied in the linear limit that $\delta\textbf{R}$ is parallel to $J_f^{(1)}\delta\textbf{R}$, and solving for the trajectories turns into an eigenvalue problem
\begin{equation}\label{eq: manifold eigenvalue}
    J_f^{(1)}\delta\textbf{R}=\mu\delta\textbf{R}.
\end{equation}
It then follows from substituting \eqref{eq: manifold eigenvalue} into \eqref{eq: Poincare linearization} that $ \textbf{f}^{(n)}(\textbf{R}+\delta\textbf{R})\approx \textbf{R}+\mu^n\delta\textbf{R}$, so any $|\mu|<1$ is stable and approaches the X-point as $n$ increases, while any $|\mu|>1$ is unstable and departs. It can be shown that all X-points have one stable and one unstable eigenvalue. Similarly, there exist one stable and one unstable eigenvector $\delta\textbf{R}$, which determine the linear direction of the trajectory. For a non-stochastic magnetic field, a stable manifold of one X-line should overlap with the unstable manifold of an adjacent X-line and form a clean separatrix. We therefore determined the W7-X separatrix by computing the union of the stable and unstable manifolds about each X-point. To do so, we first determined the stable and unstable eigenvectors of each W7-X X-point that correspond to the separatrix by solving the eigenvalue problem \eqref{eq: manifold eigenvalue}. We then generated 40 points $\textbf{R}+\epsilon\delta\textbf{R}$ in the linear regime on each manifold using equally spaced values of $\epsilon$ up to $\epsilon=10^{-4}\textrm{ m}$ with unit length $\delta\textbf{R}$, and performed 15 Poincaré mappings; for the stable manifolds we traced backwards, as stable field lines approach rather than depart an X-point. 

\begin{figure}
    \centering
    \includegraphics[width=1\linewidth]{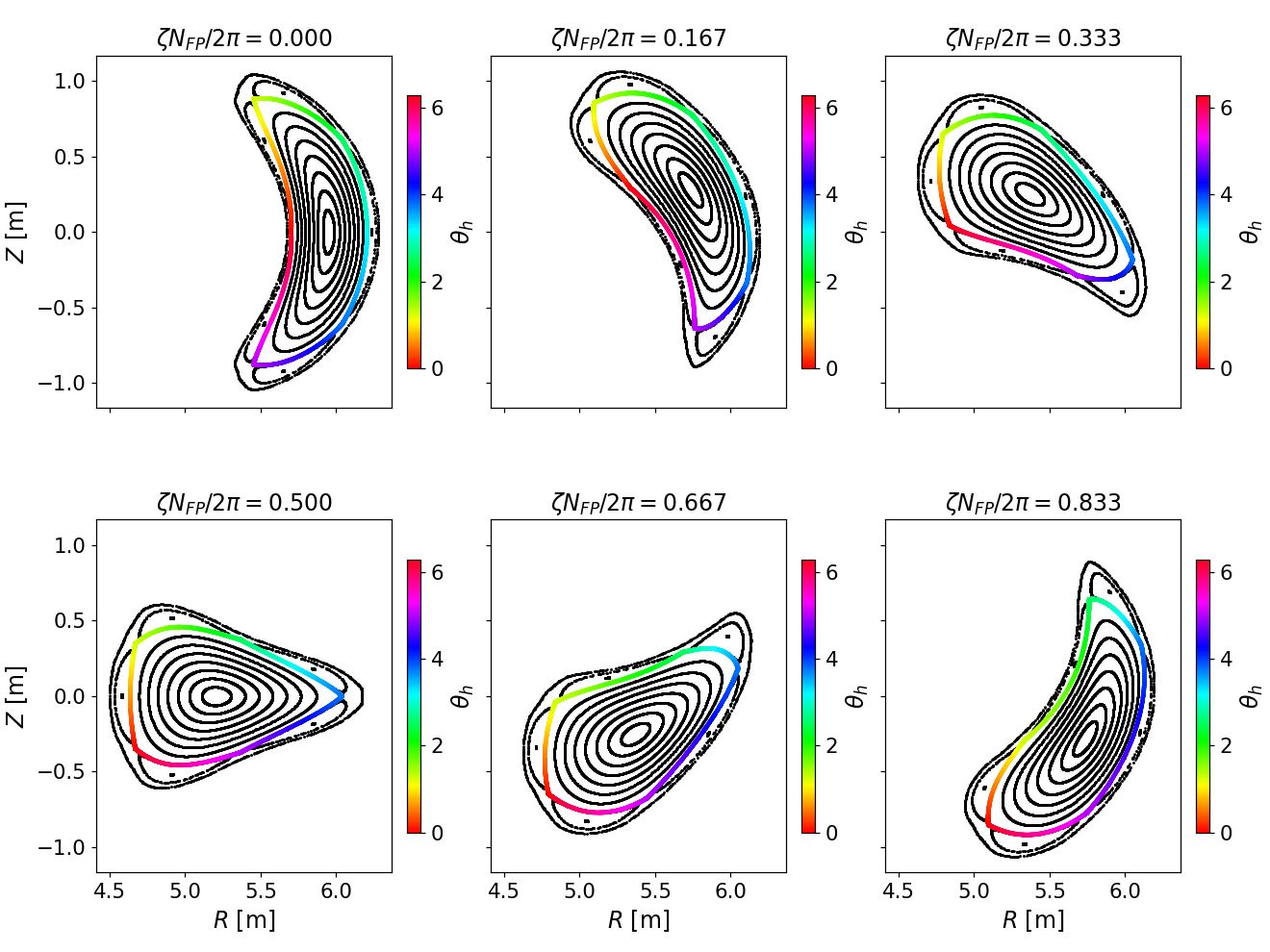}
    \caption{The W7-X separatrix (rainbow) computed with the manifold method superimposed on top of a Poincaré plot of the vacuum field (black). Here, the color plot represents the values of $\theta_h$ assigned to the separatrix by \eqref{theta_h assignment}.}
    \label{fig:W7-X separatrix}
\end{figure}

Unlike the 2D case in which each point on the separatrix has a poloidal coordinate $\theta$ that was automatically assigned, here we have to define the $\theta_h$ of each point. The conditions were that the corners be equally spaced in $\theta_h$, by $2\pi/m_b$ (this follows from \eqref{P} being constructed to go to zero at each corner), that $\theta_h$ maintain the stellarator symmetry of the separatrix, and that it vary smoothly. We chose to define the $\theta_h$ value of a point on the separatrix in a way that meets these criteria using the heuristic
\begin{equation}\label{theta_h assignment}
    \theta_h(\textbf{R}_b)\coloneq\frac{2\pi}{m_b}\left(k-1+\frac{d_{k-1}(\textbf{R}_b)}{d_{k-1}(\textbf{R}_b)+d_k(\textbf{R}_b)}\right),
\end{equation}
where $\textbf{R}_b$ is some location on the separatrix between the $k-1\textrm{th}$ and $k\textrm{th}$ X-point, and $d_k(\textbf{R}_b)$ and $d_{k-1}(\textbf{R}_b)$ are the Euclidean distances from $\textbf{R}_b$ to the respective X-point. In Figure \ref{fig:W7-X separatrix}, we show the separatrix we obtained by computing the manifolds superimposed on a Poincaré plot of the vacuum field, as well as the $\theta_h$ values that were assigned to each point using \eqref{theta_h assignment}. Note how $\theta_h$ revolves to follow each X-point as the toroidal angle is incremented.

\begin{figure}
    \centering
    \includegraphics[width=0.75\linewidth]{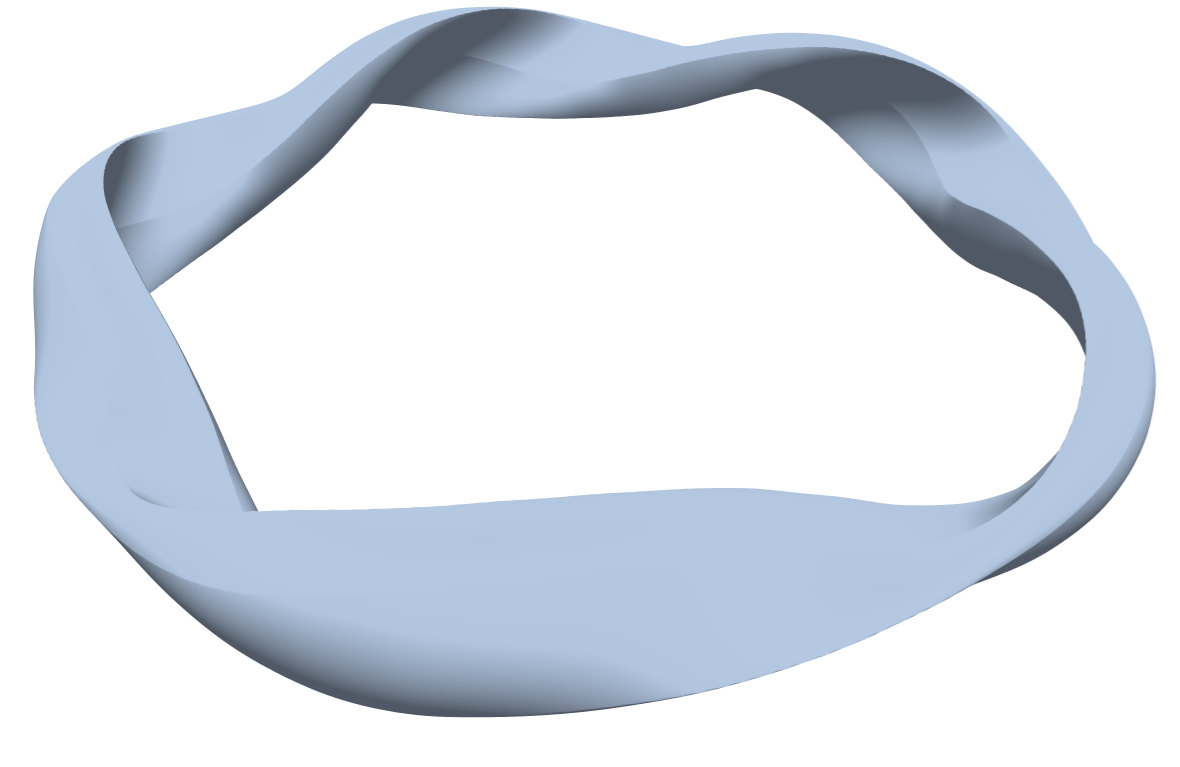}
    \caption{The $\rho=1$ ridge basis surface fitted to the W7-X $\iota=5/5$ vacuum separatrix, using the parameters $M=10$, $\tilde M=8$, $N=\tilde N=12$, and $\gamma=0.75$.}
    \label{fig:3d boundary fit surface}
\end{figure}
A final piece we had to consider was that the manifold tracing method generated an undesirable sampling of points. First, it generated approximately 6,000 values for a single cross-section, a number exceedingly unnecessary for the Fourier-Zernike resolutions we work with and at which the computational cost would be excessive. Moreover, the asymptotic behavior of X-lines means that the generated points cluster very heavily near the X-points themselves and would intrinsically overweight any fit towards the corners. In order to account for these facts, we implemented an algorithm to downsample the results and prune out unnecessary data: a grid of uniformly spaced $\theta_h$ values is supplied, and the closest $\theta_h$ points from the data are selected. From the thousands of points generated initially, this pruning algorithm created a highly uniform sample set $\theta_{h,i}$, where $i$ indexes the points. 

\begin{figure}
    \centering
    \includegraphics[width=0.75\linewidth]{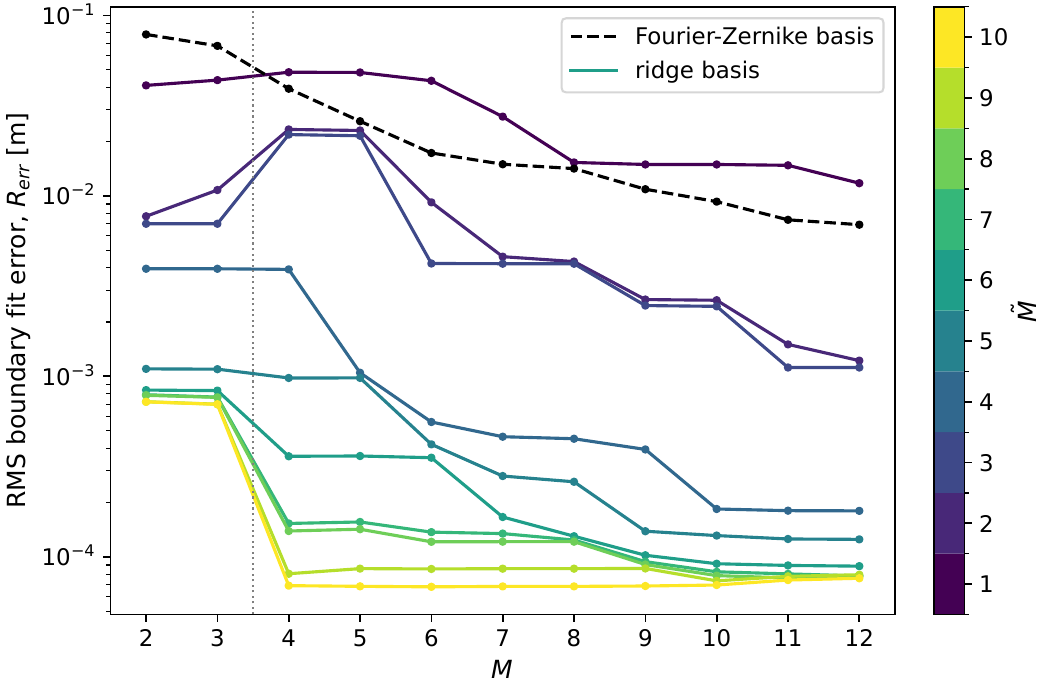}
    \caption{A resolution scan in $M$ and $\tilde M$ of the error of the LCFS fit to the separatrix of the 3D W7-X system using the Fourier-Zernike \eqref{Fourier-Zernike basis} and ridge bases  (\ref{flux surface expansion}-\ref{P}), with $N=\tilde N=12$ and, for the ridge basis, $\gamma=0.75$. Points to the left of the vertical dotted line indicate resolutions at which there were too few DOFs to satisfy the ridge basis' constraints. The boundary fit error is given by \eqref{3D boundary fit error}.}
    \label{fig:3D fit error res scan}

    \vspace{1.5em}\centering
    \includegraphics[width=0.75\linewidth]{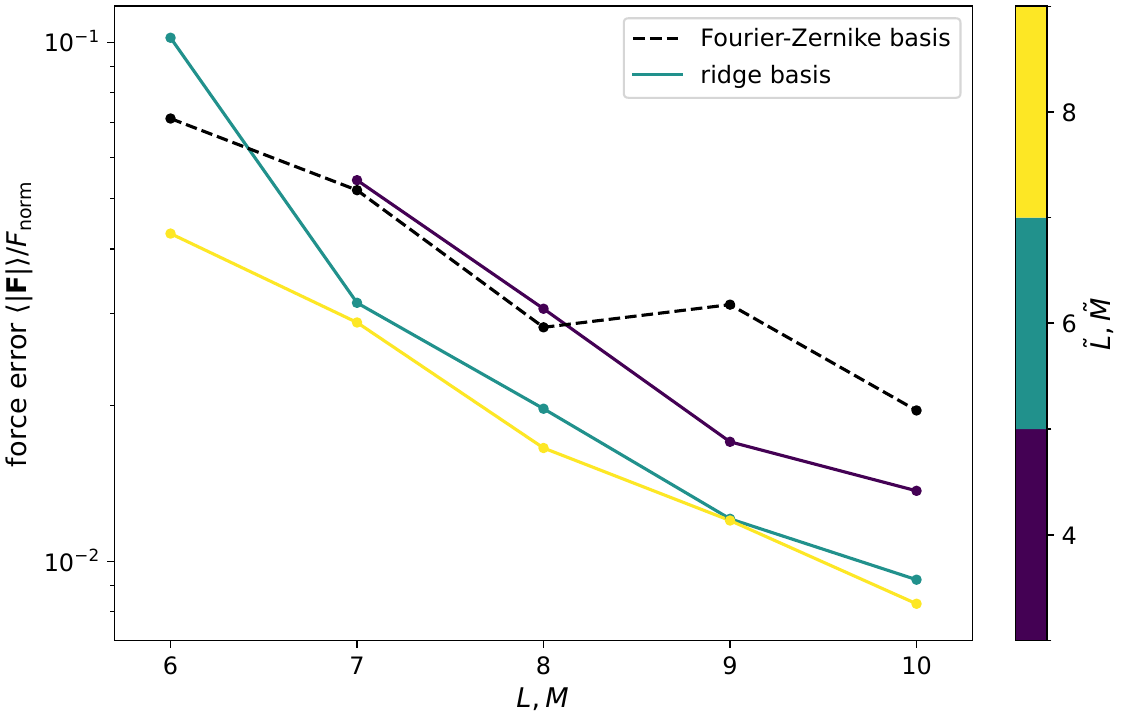}
    \caption{A resolution scan in $L=M$ and $\tilde L=\tilde M$ at $\tilde N=N=12$ of the force balance error (normalized by \eqref{eq:2D F norm}) for the 3D W7-X system using a soft boundary ridge basis solve with the parameter choices $\gamma=0.75$ and $W=10$, and a normal hard boundary Fourier-Zernike solve.}
    \label{fig:3d force resolution scan}
\end{figure}

The method of boundary fitting that we use here is quite similar to the method employed with the two-dimensional model in Section \ref{subsec:2D basis}, albeit implemented in \code{DESC}: we minimized the RMS error
\begin{equation}\label{3D boundary fit error}
    R_\textrm{err}^2\coloneq\langle|\textbf{R}(1,\theta_{b,i},\zeta_{b,i})-\textbf{R}_b(\theta_{b,i},\zeta_{b,i})|^2\rangle_i,
\end{equation}
requiring the boundary to pass through the X-lines for both bases and regularizing by an SVD truncation, with the ridge basis additionally constrained by \eqref{grad A conditions}. Here, $\theta_{b,i}$ and $\zeta_{b,i}$ characterize positions on the boundary, and $\theta_b$ can be computed from $\theta_{h,i}$ using \eqref{helical coordinates}. We chose $\gamma=0.75$ from boundary fit and force balance error scans as in Section \ref{sec: 2D}, though do not include the plots here for brevity. In Figure \ref{fig:3d boundary fit surface}, we show a three-dimensional plot of the fitted surface. We show plots of the boundary fit error as a resolution scan in Figure \ref{fig:3D fit error res scan}. Note similar behavior to the 2D resolution scan as seen in Figure \ref{fig:2D fit error resolution scan}, where the addition of sharp modes easily improves fit error far beyond what the Fourier-Zernike basis can achieve. For conciseness, we do not show a boundary fit plot like Figure \ref{fig:2D-fit} in two dimensions, though we note the 3D results are not dissimilar. 

\subsection{Equilibrium solve}\label{subsec:3D equilibrum solve}
The W7-X equilibrium solve was also markedly similar to the equilibrium solve of the 2D case. We implemented the ridge basis and its constraints in \code{DESC}, and created for it a grid that possessed the correct $m_b$ symmetry. As inputs, we chose a zero pressure profile and, arbitrarily, $\iota(\rho)=0.5+0.5\rho^2$, which matches the expected $\iota_b=5/5$. Note that, under this $\iota$ profile, only the boundary comes from the vacuum field and the equilibrium carries force-free current. Rather than \eqref{2D force penalty}, we used \code{DESC}'s force penalty which minimizes the force balance residual \eqref{eq:force balance residual}, and we implemented the boundary fit penalty \eqref{boundary fit penalty} as described in Section \ref{subsec:2D equilibrum solve}. Like in Section \ref{sec: 2D}, we normalize the reported force error throughout this Section by a single volume-averaged value \eqref{eq:2D F norm}, this time obtained from a high-resolution $L=M=13$ and $N=12$ hard boundary Fourier-Zernike solve. As before, we also found it important to use a continuation method in the radial and poloidal resolutions. For this, we followed the procedure of Section \ref{subsec:2D equilibrum solve} but increased $\tilde M$ in steps of two. This time, to account for the fact that the ridge basis description for $\lambda$ \eqref{eq: lambda full form} has far fewer DOFs than the description for $R$ and $Z$ (\ref{flux surface expansion}-\ref{P}) at similar resolutions, we assigned resolutions according to the heuristic $L_\lambda= L+2$, $ M_\lambda= M+2$, and $ N_\lambda= N$, where $ L_\lambda$, $ M_\lambda$, and $ N_\lambda$ are the resolutions for the $\lambda$ function when expanded in the ridge basis. 

As this ridge basis contains a number of different parameters that control resolution, we first examine the impact of resolution on equilibrium solves. To do so, we plot in Figure \ref{fig:3d force resolution scan} the force balance error for the ridge basis as a scan in the smooth and sharp resolutions, and compare to a standard hard boundary Fourier-Zernike solve. To reduce the dimensionality of the plot, we show the solutions for $L=M$ and $\tilde L=\tilde M$, at the fixed $N=\tilde N=12$; it may be possible to further optimize $L$, $M$, $\tilde L$, and $\tilde M$ individually, though for the purposes of scope we did not try to do so. We also chose the weight $W=10$ from a weight scan over the mean force balance error at $M=7$ and $\tilde M=6$. We note first that we did not obtain good solutions for smaller choices of either the smooth or sharp resolution. Here, the smooth resolution must be at least $L=M=6$ in order to ensure that the solves have nested surfaces and have enough degrees of freedom to satisfy the linear constraints. Similarly, we found that the optimizer cannot find nested equilibrium solutions below a minimum sharp resolution $\tilde L=\tilde M=4$. Beyond this, we can unsurprisingly see from the plot that further increases to both the smooth and sharp resolutions reduce force error, and the smooth resolution seems to have a stronger impact. 

\begin{figure}
    \centering
    \includegraphics[width=1.0\linewidth]{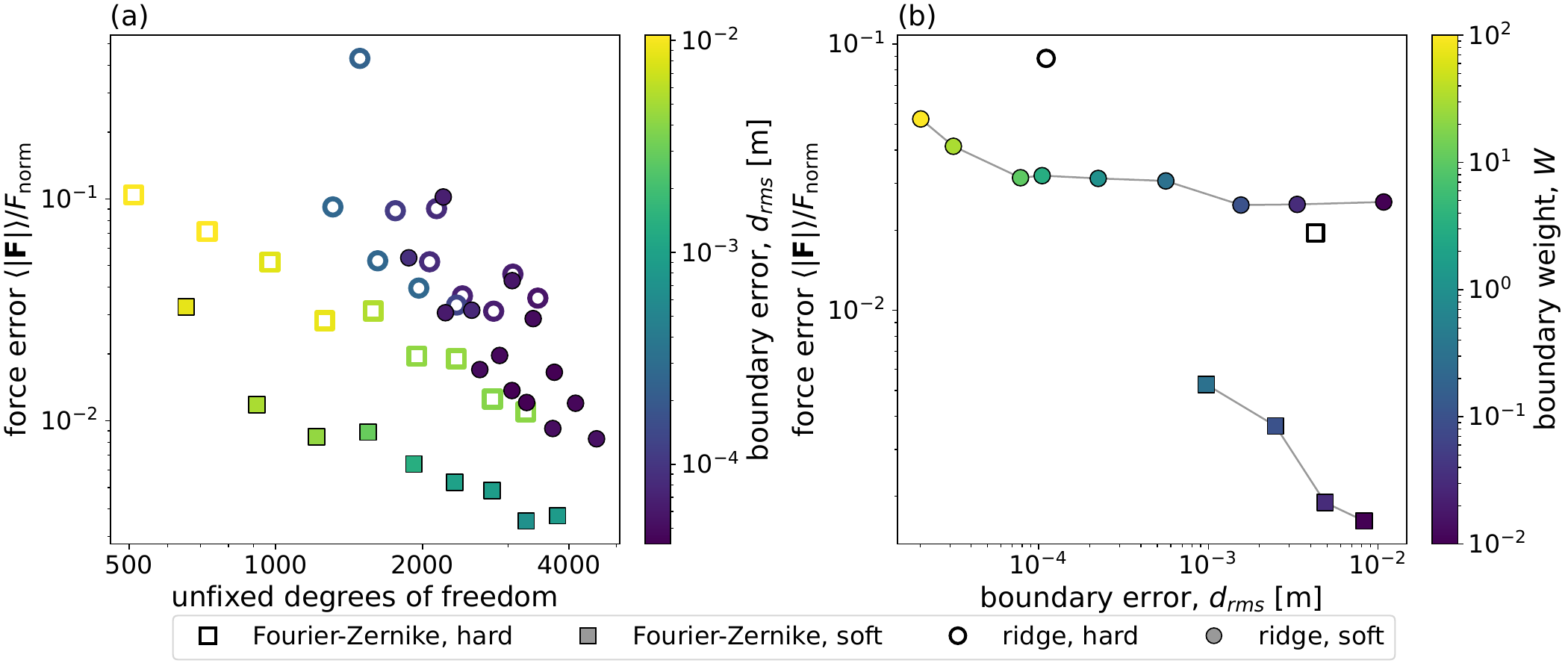}
    \caption{Two subplots illustrating tradeoffs between the ridge basis and Fourier-Zernike basis, and soft and hard fixed boundary methods, for the 3D W7-X system. Plot (a) is a comparison between force balance error and number of unfixed DOFs of each solve across a range of solves, with the colorbar illustrating the boundary fit accuracy of each; there, the ridge basis solves are all at $W=10$ and the Fourier-Zernike solves at $W=1/\sqrt{10}$. Plot (b) is a comparison between the force balance error and boundary fit error, while the soft boundary weight is scanned. Here, the solves are held at fixed resolutions that give each basis a comparable number of degrees of freedom: $L=M=7$, $\tilde L=\tilde M=6$ for the ridge basis (1760 DOFs with a hard boundary, 2525 with a soft boundary) and $L=M=10$ for the Fourier-Zernike basis (1947 with a hard boundary, 2331 with a soft boundary), with $N=\tilde N=12$. In both plots, the ridge basis uses $\gamma=0.75$.}
    \label{fig:3D tradeoffs}
\end{figure}

Similarly to Section \ref{subsec:2D equilibrum solve}, we next compare the tradeoffs in force balance error and boundary fit error between the ridge basis and Fourier-Zernike basis, which we illustrate through Figure \ref{fig:3D tradeoffs} in two subplots. Because the resolutions of the ridge and Fourier-Zernike bases are defined differently, we plot in subplot (a) the force balance error against the number of unfixed DOFs for a range of different resolutions, colored by the boundary fit error. Both soft and hard fixed boundary solves are shown, where we chose typical values for the soft boundary weight ($W=10$ for the ridge basis, $1/\sqrt{10}$ for the Fourier-Zernike). Perhaps the key takeaway is that the soft boundary ridge basis in comparison to standard hard fixed boundary Fourier-Zernike solves at a matched number of degrees of freedom obtains around one to five times worse force balance error but at far improved boundary accuracy. Interestingly, at a matched number of degrees of freedom, the soft boundary Fourier-Zernike solves also show noticeably lower force balance error than all other types of solve and a higher boundary accuracy than the hard fixed boundary Fourier-Zernike solves, though they still lag well behind the ridge basis in terms of boundary accuracy. A similar, albeit less consistent, trend holds for the ridge basis, where its soft boundary solves on average give slight force balance and boundary accuracy improvements compared to the hard boundary solve. It is also worthwhile to note that the force error for the ridge basis follows a steeper convergence rate than for the Fourier-Zernike basis. 

To more directly compare the tradeoffs between the force balance and boundary fit errors, in subplot (b) we plot these quantities against one another for both bases and both fixed boundary methods, with the soft boundary solves colored by various boundary weights. Unlike before, we hold each basis at a single resolution, chosen to give a similar number of unfixed DOFs: $L=M=7$, $\tilde L=\tilde M=6$ for the ridge basis (1760 with a hard boundary, 2525 with a soft boundary) and $L=M=10$ for the Fourier-Zernike basis (1947 with a hard boundary, 2331 with a soft boundary), with $N=\tilde N=12$. Matching the trend of subplot (a), the soft boundary ridge basis solve gives force balance errors approximately one to three times worse than an ordinary hard fixed boundary Fourier-Zernike solve, but at up to two orders of magnitude better boundary error. The soft boundary Fourier-Zernike solves give the lowest force balance errors overall, though the ridge basis still significantly outperforms them in terms of boundary accuracy; we could not obtain any lower boundary error for the soft boundary Fourier-Zernike solves as higher weights would cause the flux surfaces to no longer remain nested. 

\begin{figure}[!tp]
    \centering
    \includegraphics[width=0.8\linewidth]{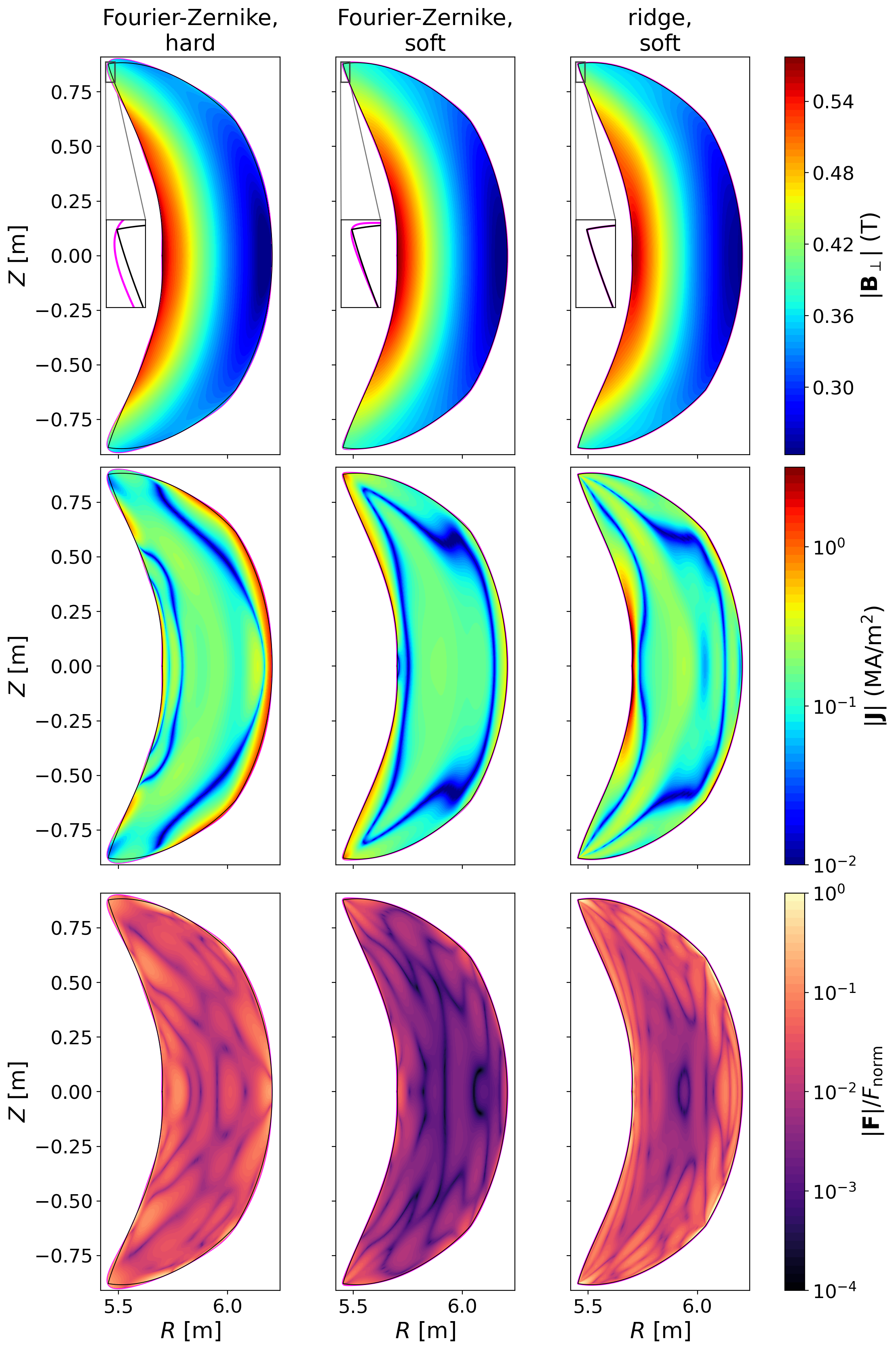}
    \caption{A comparison of the poloidal field magnitude, current density magnitude, and force balance error (normalized by \eqref{eq:2D F norm}) on the $\zeta=0$ cross-section of the W7-X system. The columns show the Fourier-Zernike basis at $L=M=10$ with a hard boundary and with a soft boundary ($W=1/\sqrt{10}$), and the ridge basis at $L=M=7$, $\tilde L=\tilde M=6$, $\gamma=0.75$ with a soft boundary ($W=10$), all with $N=\tilde N=12$. Black lines show the target separatrix and magenta lines show the $\rho=1$ surface of each solution.}
    \label{fig:3d quantities comparison}
\end{figure}

We continue onward by showing in Figure \ref{fig:3d quantities comparison} heatmaps of three quantities—the poloidal field, current density, and normalized force balance error—in the $\zeta=0$ cross-section. The examples we choose use the boundary weights of Figure \ref{fig:3D tradeoffs}(a) and the resolutions of Figure \ref{fig:3D tradeoffs}(b). We give three cases: hard fixed boundary Fourier-Zernike, soft fixed boundary Fourier-Zernike, and soft fixed boundary ridge; we do not include the hard fixed boundary ridge basis as this tends to have a worse force balance error. Prior to examining the heatmaps, the plot can be used as a visual comparison of the boundary fit: the hard boundary Fourier-Zernike solve clearly struggles to fit the corners, while the soft boundary Fourier-Zernike solve is much improved. Only the ridge basis solve, however, is able to precisely match the corner shape. The poloidal field and current density heatmaps all align well with one another apart from some differences in the current density along the LCFS, with the greatest similarities being seen amongst the magnetic field plots and between the two soft boundary solves. Unlike in Section \ref{sec: 2D}, the current density here notably stays bounded, as the rotational transform has a finite derivative at the boundary and the pressure is zero, and we were able to plot it all the way up to $\rho=1$. In the heatmaps of the force error, the soft boundary Fourier-Zernike solve is best, though the soft boundary ridge basis solve shows a comparable magnitude to the hard boundary Fourier-Zernike solve on average. Unlike in Section \ref{sec: 2D}, the force balance error for the ridge basis stays bounded at the LCFS since its current density is similarly bounded. 

\section{Discussion and conclusion}
\label{sec: discussion}
As documented in this work, we constructed a novel ridge basis for the cylindrical coordinates $(R,Z)$ and stream function $\lambda$ that allows for the representation of arbitrary flux surfaces including a rational separatrix that contains X-lines. We calculated ideal MHD fixed-boundary equilibria with this basis for two boundaries containing sharp corners: a two-dimensional pentagonal separatrix, using an independent Python code, and the W7-X vacuum separatrix, using our implementation in \code{DESC}. Compared to a standard hard boundary Fourier-Zernike solve at a similar number of degrees of freedom, the ridge basis with a soft boundary reduced the boundary error by a factor of around twenty in the two-dimensional system and fifty to one hundred for W7-X. The field error in the two-dimensional system was also nearly six times lower, while the force balance error for W7-X was typically one to five times higher. The soft boundary method was useful in its own right, as it lowered both the force balance and boundary errors of the Fourier-Zernike basis for W7-X. These solves had the lowest force balance error at a given number of degrees of freedom, but their boundary error remained ten to twenty times higher than that of the ridge basis. The ridge basis solves reliably gave nested flux surfaces, provided that the resolution was high enough, the boundary weight was not too strict, and a continuation method was used.

\begin{figure}
    \centering
    \includegraphics[width=1\linewidth]{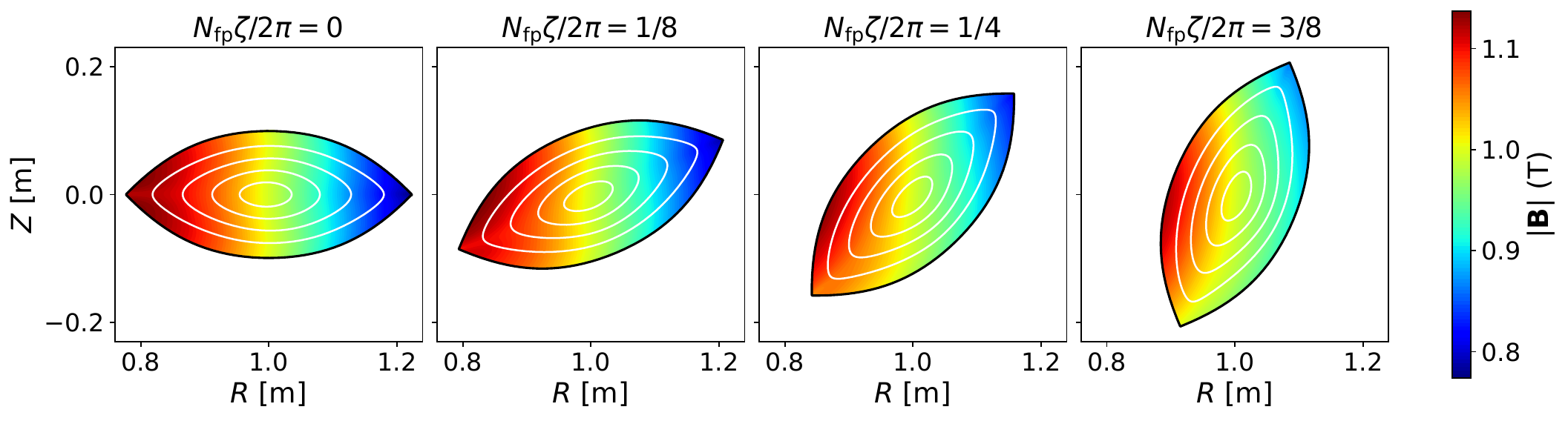}
    \caption{The magnetic field strength of a four field-period rotating lemon equilibrium, with a boundary based on \cite{elder2026stellarator}. The equilibrium was solved with the ridge basis and a soft boundary at $L=M=\tilde L=\tilde M=6$, $N=\tilde N=3$, $\gamma=0.5354$, and $W=10$, with $\iota(\rho)=1+\rho^2$ and $p(\rho)=4(1-\rho^2)^2$.}
    \label{fig:lemon}
\end{figure}

Immediately, the ridge basis can be used for a number of interesting applications. Though this paper focused on fitting boundaries to pre-existing separatrices and validating the accuracy of equilibrium solves with them, the ridge basis could also be used in Stage I optimization to design new equilibria, as it gives direct control over the locations and angles of the boundary's sharp corners. In this vein, we demonstrate in the tutorial mentioned in the Introduction that a sharp rotating lemon boundary based on \cite{elder2026stellarator} can be created with only six coefficients. The resulting equilibrium, shown in Figure \ref{fig:lemon}, has nested flux surfaces and maintains both sharp corners as the cross-section rotates toroidally. The same control could be used to shift X-point locations and thereby adjust divertor strike patterns, or to study how the shape of a separatrix affects divertor design criteria such as heat and particle flux through divertor legs. Finally, the ridge basis could be implemented for free boundary solves, and perhaps be used to design separatrices that are resilient to changes in plasma $\beta$, as machines must inherently transition from vacuum to finite $\beta$ during startup.

Throughout this paper, we specifically explored a resonant divertor-like case in which the ridge extends toroidally until meeting itself, though our method could presumably be generalized to a non-resonant divertor-like case, too. One way to do this would be to treat the parameter $\gamma$ as some field $\gamma(\theta,\zeta)$ specified by the user, where we note that $\gamma\rightarrow 1$ will smooth out any corner; it may be necessary to choose $\gamma$ slightly below one since we found in Section \ref{sec:R and Z} that $\gamma=1$ causes the sharp coefficients to grow without bound. It would also be interesting to evaluate how robust the locations of the sharp corners are after a Stage II optimization, especially in the context of two papers mentioned earlier: the paper  \cite{gaur2025omnigenous} by Gaur \textit{et al}. that approximated the corners with a high-resolution Fourier-Zernike basis documented a difficulty in ensuring robustness, though the rotating lemon paper \cite{elder2026stellarator} showed much more success with its exact representation of a corner. In a similar vein, it would be interesting to see how robust the ridge basis' predictions are to stochasticity under Stage II optimization as the basis' sharp boundary is perfectly clean, something that does not typically exist in stellarators. Such results would be particularly enlightening in light of recent studies that indicated chaos is a driver of transport near separatrices and may impact the relative importance of different X-points \cite{smiet2025turnstile, davies2025topology}. It could also be worthwhile to further validate this methodology against analytic three-dimensional equilibria which were recently discovered, assuming separatrices for such equilibria can be found~\cite{landreman2026analytic}.

Although the ridge basis is able to generate sharp corners on a LCFS, it is only partially able to capture the physics that occurs along an X-line. Importantly, the basis guarantees a magnetic field that is continuous and bounded at the corners, and a current density that is bounded under the conditions of Section \ref{subsec: ridge basis equilibria}. The rotational transform condition is met by the power series and splines used in \code{DESC}, but not by the logarithmic profile of a physical separatrix, for which the current density of the basis becomes unbounded. The basis also does not reproduce the hyperbolic structure \eqref{psi expansion}. Whether these are issues is, of course, subjective, as our basis operates within the framework of ideal MHD, which makes a number of assumptions of its own. Even so, a basis compatible with a physical rotational transform profile could be relevant to future investigations. As we discussed in Section \ref{sec: ridge basis}, we had previously attempted to find more physical basis forms, though the ridge basis was the closest we were able to come. Of course, we were limited in scope because we attempted to work within the Fourier-Zernike framework, and it could be potentially interesting in future works to deviate from this. For instance, it may be worthwhile to define a radial label $\rho$ and an analogue to the rotational transform using the helical flux $\psi_h$ instead of $\psi$—as mentioned earlier, the helical flux is better defined near the separatrix—as well as to more deeply investigate asymptotic behavior near a separatrix. For both these points, the reference \cite{reiman1989three} may be particularly relevant. 

The ridge basis is implemented in the \href{https://github.com/PlasmaControl/DESC/tree/smh/sharp-separatrices}{\code{smh/sharp-separatrices}} branch of \code{DESC}, and we have placed a \href{https://github.com/PlasmaControl/DESC/blob/smh/sharp-separatrices/docs/notebooks/tutorials/sharp_equilibrium.ipynb}{tutorial} in the repository. As was mentioned in the Introduction, the data and notebooks used for this study are available from Zenodo~\cite{hurwitz2026dataset}. 

\section{Acknowledgments}
We want to thank Bob Davies, Todd Elder, Annika Zettl, Rogerio Jorge, and Rory Conlin for helpful discussions. We used Claude to assist with some coding and derivations, all of which was checked by hand. This work was supported by a grant from the Simons Foundation (No. 560651, T. A.). This work was also supported by the U.S. Department of Energy under Contract DE-FG02-93ER54197. Matt Landreman is a consultant for Type One Energy Group. 

\appendix

\section{Rotational transform of the 2D system}\label{appendix: 2D model rotational transform}
\begin{figure}
    \centering
    \includegraphics[width=0.5\linewidth]{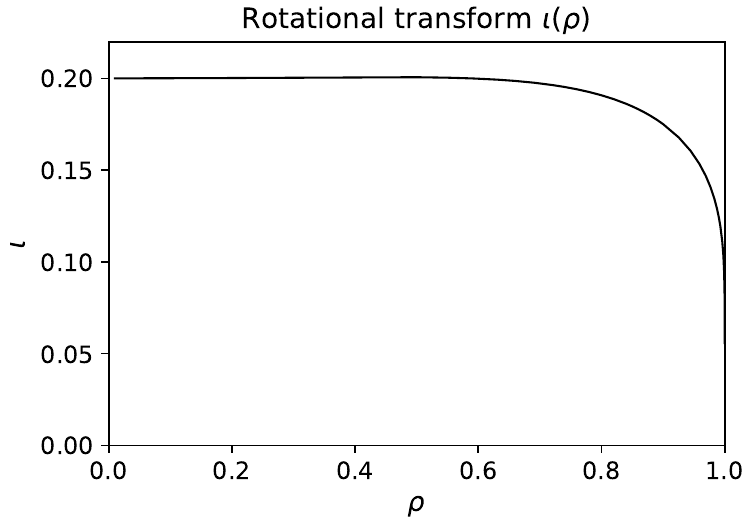}
    \caption{Rotational transform of the 2D model as a function of the toroidal-flux coordinate $\rho$, computed up to $\rho=1-10^{-6}$.}
    \label{fig:2D iota}
\end{figure}

In order to approximate the magnetic field of the two-dimensional system (\ref{eq: 2D model}, \ref{eq: 2D system auxiliary}) with the flux coordinate representation  \eqref{B}, we calculate the rotational transform $\iota$. To do so, let us introduce $d\ell$ as the differential arclength along a contour of fixed $\psi_p$. Equating slopes, we have that along a single field line $dz/d\ell=B_z/|\textbf{B}_\perp|$, where $\textbf{B}_\perp=\hat{\textbf{z}}\times\nabla\psi_p$ is the magnetic field in a cross-section of constant $z$. The rotational transform is defined as the number of poloidal transits per toroidal transit of a field line. In this system where $\zeta\rightarrow z$, $\Delta z/2\pi=1$ would correspond to a single toroidal transit. Therefore, the rotational transform would be $\iota=2\pi(\textrm{number poloidal transits})/\Delta z=2\pi/\oint (dz/d\ell)d\ell$. From above, we therefore have that
\begin{equation*}
    \iota(\psi_p)=\frac{2\pi}{\oint d\ell B_z(\psi_p)/|\nabla\psi_p|}. 
\end{equation*}
To use $\iota$ as an input, we tabulate $\psi(\psi_p)$ and set $\rho=\sqrt{\psi/\psi_b}$, where $\psi_b\approx10.06$ Wb is the toroidal flux inside the separatrix. For the two-dimensional system the calculated rotational transform is shown in Figure \ref{fig:2D iota}. Note that it indeed asymptotically approaches zero at the boundary, though the $\rho=1$ point itself is not computed; in \cite{reiman1989three} it was shown with an expansion in small helical flux that the asymptotic behavior is logarithmic. 

\section{Linear least-squares}\label{Appendix: LSQ}
Consider the unconstrained linear least squares problem
\begin{equation}\label{eq: unconstrained least squares}
    \min_x|Ax-b|^2.
\end{equation}
Note here that $A$ is taken to be some arbitrary matrix. It can be shown rather simply that the condition the minimizer satisfies is 
\begin{equation}\label{eq: unconstrained least squares 2}
    A^T(Ax-b)=0,
\end{equation}
as the solution $x$ must yield an $Ax-b$ in the null space of $A^T$. Suppose now that we perform a singular value decomposition (SVD) of $A$ as
$$A=U\Sigma V^T,$$
where if $A$ is an $M\times N$ matrix, then $U$ is an $M\times M$ orthonormal matrix, $\Sigma$ is an $M\times N$ rectangular diagonal matrix with singular values ordered from greatest to least, and $V^T$ is an $N\times N$ orthonormal matrix. It can then be shown that the solution to \eqref{eq: unconstrained least squares 2} is 
\begin{equation}\label{SVD solution}
    x=V\Sigma^{\dagger}U^T b,
\end{equation}
where $\Sigma^\dagger$ is the pseudo-inverse of $\Sigma$. 

In many stellarator problems, the matrix $A$ may describe an ill-posed problem in which multiple solutions $x$ yield nearly-identical $b=Ax$. The implication of this is that there are some singular vector directions nearly but not completely in the null space of $A$. Were $x$ to vary along these it could give minute improvements to  \eqref{eq: unconstrained least squares}, though the fact that small singular values have a very large inverse implies that $x$ can change wildly through \eqref{SVD solution}. In order to regularize the problem, a simple method then is to truncate the singular value decomposition and write that $1/\sigma_i\rightarrow 0$ in the pseudo-inverse $\Sigma^\dagger$ for $\sigma_i<\sigma_\textrm{threshold}$. 

A particular nuance of this work is that we have to solve constrained linear least squares problems like
\begin{equation}\label{eq: constrained LSQ}
    \min_x|Ax-b|^2 \textrm{ subject to } Cx=d.
\end{equation}
In order to solve this, let us give $C$ its own SVD as $C=U_C\Sigma_CV^T_C$. We are then free to write the solution to $Cx=d$ as
\begin{equation}\label{eq: constrained SVD x and y}
    x(y)=x_0+V_{\textrm{ null(C)}}y
\end{equation}
where $x_0$ is the minimum-norm solution found from \eqref{SVD solution} but for $Cx=d$, $V_{\textrm{ null(C)}}$ is the subset of $V_C$ spanning the null space of $C$, and $y$ is some arbitrary vector. As $V_{\textrm{ null(C)}}$ corresponds to the null space of $C$, any $y$ will keep the result $Cx(y)=d$ unchanged. Substituting in the result $x=x(y)$, we find that \eqref{eq: constrained LSQ} reduces to
\begin{equation}
    \min_y|Ax(y)-b|^2=\min_y|AV_{\textrm{null}(C)}y-(b-Ax_0)|^2.
\end{equation}
This has an SVD solution according to \eqref{SVD solution}, and $x=x(y)$ can be re-determined through \eqref{eq: constrained SVD x and y}. Truncating the reduced matrix $AV_{\textrm{null}(C)}$ keeps the constraints exact.

\bibliographystyle{plain}
\bibliography{main.bib}

\end{document}